\documentclass[aps,prd,twocolumn,superscriptaddress,nofootinbib,floatfix,10pt]{revtex4-2}

\usepackage{graphicx}
\usepackage{amssymb}
\usepackage{amsmath}
\usepackage{hyperref}
\usepackage{color}
\usepackage{bm}

\begin{document}

\title{Traversable Hyperbolic Wormholes with Exterior Anti-Schwarzschild Vacua: Pure Surface-Tension Thin Shells and Bounded Bulk Exotic Deficit}

\author{G. Abell\'an}
\email{gabriel.abellan@ciens.ucv.ve}
\affiliation{Departamento de F\'isica, Universidad Central de Venezuela, Caracas 1050, Venezuela}
\affiliation{Astrum Drive Technologies, Dallas Pkwy Unit 120 B, Frisco, TX 75034, USA}

\author{D. Brito}
\email{daniel.brito@ciens.ucv.ve}
\affiliation{Departamento de F\'isica, Universidad Central de Venezuela, Caracas 1050, Venezuela}

\date{\today}

\begin{abstract}
We construct two exact physical classes of static traversable wormholes admitting two-dimensional hyperbolic spatial symmetry matched to an exterior Anti-Schwarzschild vacuum across a Lanczos-Israel boundary thin shell. While the throat flare-out constraint intrinsically requires violation of the Null Energy Condition in both spherical and hyperbolic geometries, the constant negative Gaussian curvature of the two-dimensional hyperbolic slice fundamentally shifts the global stress-energy balance and spatial embedding. For zero-tidal-force configurations, the interior spatial geometry forms an exact catenoid of revolution. Continuous metric matching uniquely fixes the junction radius, revealing an absolute physical lower mass threshold. Across this junction, the boundary thin shell carries vanishing surface mass density and strictly positive surface tension, acting purely as a mechanical boundary membrane containing the interior fluid pressure. We derive an exact closed-form expression for the total bulk Null Energy Condition deficit integral, proving that this deficit is bounded from above and vanishes continuously as the exterior mass approaches its critical minimum threshold. A linearized dynamic stability analysis determines the critical surface sound speed threshold for stable radial oscillations. To incorporate non-vanishing tidal accelerations, we develop a semiclassical Casimir-driven wormhole, deriving its exact metric functions, matching constraints, and throat tidal forces. Finally, an exact analytical evaluation of radial geodesic transit times demonstrates that traversability requires non-zero initial inward radial momentum, with transit durations diverging near rest and decaying inversely with traveler energy in the relativistic regime. We discuss how hyperbolic spatial symmetry provides regular theoretical cavity models and naturally accommodates semiclassical quantum vacuum stress tensors, while outlining the physical caveats associated with non-asymptotic flatness and topological compactification.
\end{abstract}

\maketitle

\section{Introduction}

Static spacetimes in General Relativity provide fundamental models for compact astrophysical objects, black hole interiors, and horizon thermodynamics \cite{Rindler, Caroll, Rosen, Allstatic0, Allstatic, Lane-Emden}. In standard spherical symmetry, Birkhoff's theorem establishes the Schwarzschild metric as the unique exterior vacuum. However, an observer freely falling through the event horizon at $r = 2M$ experiences a radical causal transition: the temporal Killing vector field becomes spacelike, rendering all timelike trajectories non-static and driving infalling matter inexorably toward the central curvature singularity \cite{Rindler, Caroll, Rosen}. 

To bypass the inevitability of central singularity formation and preserve global staticity, Herrera and collaborators \cite{Herrera:2018mzq} proposed replacing the interior black hole domain ($r < 2M$) with a hyperbolically symmetric manifold described by the line element:
\begin{equation}\label{hyperbolic_empty_metric}
\begin{split}
ds^2 = &-\left(\frac{2M}{r}-1\right)dt^2 + \frac{dr^2}{\frac{2M}{r}-1} \\
&+ r^2\left(d\theta^2 + \sinh^2\theta \, d\phi^2\right),
\end{split}
\end{equation}
where $M$ denotes the mass parameter. Line element (\ref{hyperbolic_empty_metric}) represents an Anti-Schwarzschild vacuum solution \cite{lobo2010possibility}. Unlike the standard Schwarzschild interior, the metric coefficient $2M/r - 1$ remains strictly positive for $r < 2M$, so that the Killing vector field $\partial_t$ remains timelike throughout the entire interior region. Furthermore, the constant negative Gaussian curvature ($K = -1/r^2$) of the two-dimensional spatial sections introduces an effective gravitational repulsion that deflects geodesic observers away from the coordinate center $r = 0$, forming a natural inner cavity \cite{Hyperbolic, KG}. As noted by Lobo and Mimoso \cite{lobo2010possibility}, extending (\ref{hyperbolic_empty_metric}) to the Riemann-flat limit $r \to \infty$ yields the pseudo-Euclidean metric $ds^2 = -dt^2 - dr^2 + r^2(d\theta^2 + \sinh^2\theta \, d\phi^2)$ of non-Lorentzian signature $(-,-,+,+)$, which lacks a radial light-cone structure and motivates confining physical Lorentzian solutions to the bounded domain $r < 2M$.

Traversable wormholes, originally envisioned by Flamm \cite{Flamm:2015ogy} and formalized by Einstein and Rosen \cite{Einstein}, Wheeler \cite{Wheeler, misner}, Ellis \cite{E1, E2}, and Morris and Thorne \cite{wormholes_1988_morris, morris1988wormholes}, represent non-singular topological tunnels connecting disparate regions of spacetime \cite{Visser2, Visser:1995cc, Lobo:2007zb, Lobo:2016zle, lobo}. In spherically symmetric geometries ($S^2$), maintaining an open throat against gravitational collapse strictly requires exotic matter that violates the Null Energy Condition ($\rho + P_r < 0$) \cite{Lobo0, lobo2010possibility, garattini2019casimir, Garattini:2020kqb, Sorge:2019kuh, Santos:2020taq, Mehdizadeh:2024oyd, contreras_2022_construction, Avalos:2022tqg}. The physical feasibility of such structures is intimately tied to minimizing the total amount of exotic matter required to support the geometry \cite{Visser3}.

In an earlier investigation, \'{A}valos, Brito, Fuenmayor, and Contreras \cite{Avalos:2022tqg} constructed static hyperbolic wormholes by introducing a non-vanishing complexity factor $Y_{TF}$ \cite{Complex, Annals2, IJMP} adapted to $H^2$ spatial sections. Their construction matched the interior smoothly to an exterior vacuum across a Darmois boundary without surface layers ($\sigma = 0, \tau = 0$). However, Darmois matching without thin shells forced the interior bulk fluid to carry negative energy density ($\rho < 0$) and violate the Null Energy Condition across the entire domain without an analytical bound on the exotic volume.

The present paper establishes a self-consistent alternative. By accommodating a Lanczos-Israel thin-shell junction \cite{Visser2, Forghani:2018uec} at $r = r_\Sigma$, we demonstrate how hyperbolic spatial geometry ($H^2$) coupled to a pure surface-tension membrane ($\sigma_A = 0, \tau_A > 0$) contains the interior fluid pressure. This configuration yields an analytically bounded bulk exotic deficit integral $\mathcal{I}_{\text{NEC}}^{\text{bulk}}(M) = \frac{\Omega_H r_0}{4\pi} \arccos(r_0/r_\Sigma)$ that vanishes at the minimum mass threshold $M_{\text{min}} = \frac{1}{2} r_0$. 

The manuscript is structured as follows. Section \ref{sec:field_eqs} establishes the general hyperbolic Einstein field equations and demonstrates the invariance of throat Null Energy Condition violation under arbitrary redshift functions. Section \ref{sec:model_A} develops Model A in the Zero-Tidal-Force limit ($\alpha \to 0$), deriving its bulk matter sector, exact catenoid embedding geometry, boundary matching constraints, pure surface-tension thin-shell stresses, linearized stability analysis, and analytical exotic deficit measure. Section \ref{sec:model_B} formulates Model B for quantum Casimir vacuum sources possessing non-vanishing tidal accelerations. Section \ref{sec:geodesics} inspects geodesic traversability and derives exact closed-form expressions for proper transit times. Finally, Section \ref{sec:conclusions} summarizes our findings, presenting a comparative analysis with earlier models and discussing the physical caveats, topological limitations, and theoretical implications of hyperbolic geometries.

\section{General Hyperbolic Field Equations \& Invariance Properties} \label{sec:field_eqs}

We consider a static, four-dimensional spacetime admitting two-dimensional hyperbolic spatial symmetry ($H^2$), described in local coordinates $(x^0=t, x^1=r, x^2=\theta, x^3=\phi)$ by the line element:
\begin{equation} \label{lem}
ds^2 = -e^{2\alpha(r)} dt^2 + \frac{dr^2}{1 - \frac{\beta(r)}{r}} + r^2 \left( d\theta^2 + \sinh^2\theta \, d\phi^2 \right),
\end{equation}
where $\theta \in (0, \infty)$, $\phi \in [0, 2\pi)$, $\alpha(r)$ denotes the redshift function, and $\beta(r)$ is the shape function. The throat of the wormhole is located at the minimum radial coordinate $r_0$, satisfying $\beta(r_0) = r_0$ alongside the geometric flare-out condition $\beta'(r_0) < 1$ and $\beta(r) < r$ for all $r > r_0$.

The matter distribution supporting the interior geometry ($r_0 \le r \le r_\Sigma$) is characterized by a locally anisotropic stress-energy tensor:
\begin{equation} \label{T_tensor}
T^\mu_\nu = \text{diag}\left(-\rho(r), P_r(r), P_t(r), P_t(r)\right),
\end{equation}
where $\rho(r)$ is the energy density, $P_r(r)$ is the radial pressure, and $P_t(r)$ is the transverse pressure.

Evaluating the Einstein field equations $G^\mu_\nu = 8\pi T^\mu_\nu$ for line element (\ref{lem}) with an arbitrary redshift function $\alpha(r) \neq 0$ yields:
\begin{align}
8\pi \rho(r) &= \frac{\beta'(r) - 2}{r^2}, \label{EFE_rho} \\
8\pi P_r(r) &= \frac{2\alpha'(r)}{r}\left(1 - \frac{\beta(r)}{r}\right) + \frac{2r - \beta(r)}{r^3}, \label{EFE_Pr} \\
8\pi P_t(r) &= \left(1 - \frac{\beta(r)}{r}\right) \left[ \alpha'' + (\alpha')^2 + \frac{\alpha'}{r} \right] \nonumber \\
&\quad - \frac{\beta' r - \beta}{2r^2} \left(\alpha' + \frac{1}{r}\right). \label{EFE_Pt}
\end{align}
Analyzing Eqs. (\ref{EFE_rho})--(\ref{EFE_Pt}) reveals two fundamental structural properties. First, the energy density $\rho(r)$ in Eq. (\ref{EFE_rho}) is determined entirely by the shape function $\beta(r)$ and the constant negative Gaussian curvature $K = -1/r^2$. It is completely independent of the redshift function $\alpha(r)$. Second, combining Eqs. (\ref{EFE_rho}) and (\ref{EFE_Pr}) yields the general expression for the radial Null Energy Condition:
\begin{equation} \label{NEC_r_gen}
8\pi (\rho + P_r) = \frac{2\alpha'(r)}{r}\left(1 - \frac{\beta(r)}{r}\right) - \frac{\beta(r) - \beta'(r) r}{r^3}.
\end{equation}
At the throat $r = r_0$, the first term on the right-hand side of Eq. (\ref{NEC_r_gen}) vanishes because $1 - \beta(r_0)/r_0 = 0$. Therefore, the throat radial Null Energy Condition evaluates to:
\begin{equation} \label{NEC_r_throat}
8\pi \left(\rho(r_0) + P_r(r_0)\right) = -\frac{1 - \beta'(r_0)}{r_0^2} < 0,
\end{equation}
which is strictly negative because geometric flare-out requires $\beta'(r_0) < 1$. Thus, violation of the radial Null Energy Condition at the throat is a direct geometric consequence of flare-out in hyperbolic spatial geometry, remaining completely invariant under any choice of redshift function.

To evaluate the bulk fluid across the interior domain, we monitor the standard energy conditions: Weak Energy Condition ($\rho \ge 0$), radial Null Energy Condition ($\rho + P_r \ge 0$), transverse Null Energy Condition ($\rho + P_t \ge 0$), Strong Energy Condition ($\rho + P_r + 2P_t \ge 0$), and Dominant Energy Conditions ($\rho - |P_r| \ge 0$ and $\rho - |P_t| \ge 0$).

\section{Model A: Zero-Tidal-Force Hyperbolic Wormhole} \label{sec:model_A}

In this section, we construct our benchmark wormhole geometry by enforcing the vanishing of radial tidal accelerations throughout the interior domain. This condition simplifies the geodesic dynamics and allows us to derive closed-form expressions for the bulk matter sector, the spatial embedding geometry, the exterior matching constraints, the mechanical stability of the boundary membrane, and the total exotic matter deficit.

\subsection{The Zero-Tidal-Force Limit \texorpdfstring{($\alpha \to 0$)}{(\alpha -> 0)} \& Bulk Matter Sector}

We construct Model A by taking the Zero-Tidal-Force (ZTF) limit $\alpha(r) \to 0$, such that $e^{2\alpha(r)} = 1$. This choice eliminates radial tidal accelerations ($R^r_{trt} = 0$), maximizing geodesic traversability. Simultaneously, it produces a non-vanishing derivative jump $[\alpha'] = \alpha_{\text{out}}'(r_\Sigma) - \alpha_{\text{in}}'(r_\Sigma) \neq 0$ across the junction boundary, supplying the mechanical surface tension required to match the exterior Anti-Schwarzschild vacuum.

For the shape function, we select the canonical inverse-radial profile satisfying $\beta(r_0) = r_0$ with flare-out derivative $\beta'(r_0) = -1 < 1$:
\begin{equation}
\beta_A(r) = \frac{r_0^2}{r}. \label{beta_A}
\end{equation}
Substituting $\alpha = 0$ and $\beta_A(r)$ into the field equations (\ref{EFE_rho})--(\ref{EFE_Pt}) yields the explicit interior fluid components:
\begin{align}
8\pi \rho_A(r) &= -\frac{2r^2 + r_0^2}{r^4}, \label{rho_A_explicit} \\
8\pi P_{rA}(r) &= \frac{2r^2 - r_0^2}{r^4}, \label{Pr_A_explicit} \\
8\pi P_{tA}(r) &= \frac{r_0^2}{r^4}. \label{Pt_A_explicit}
\end{align}
Evaluating the six energy conditions throughout the interior core $r \in [r_0, r_\Sigma]$ yields:
\begin{align}
	8\pi \rho_A(r) &= -\frac{2r^2 + r_0^2}{r^4} < 0, \label{rho_A_eval} \\
	8\pi(\rho_A + P_{rA}) &= -\frac{2 r_0^2}{r^4} < 0, \label{NEC_r_A_eval} \\
	8\pi(\rho_A + P_{tA}) &= -\frac{2}{r^2} < 0, \label{NEC_t_A_eval} \\
	8\pi(\rho_A + P_{rA} + 2P_{tA}) &= 0, \label{SEC_A_eval} \\
	8\pi(\rho_A - |P_{rA}|) &= -\frac{4}{r^2} < 0, \label{DEC_r_A_eval} \\
	8\pi(\rho_A - |P_{tA}|) &= -\frac{2(r^2 + r_0^2)}{r^4} < 0. \label{DEC_t_A_eval}
\end{align}
Equations (\ref{rho_A_eval})--(\ref{DEC_t_A_eval}) establish that Model A is supported by an exotic bulk fluid characterized by strictly negative energy density $\rho_A(r) < 0$ and consistent violation of radial and transverse Null Energy Conditions throughout the interior volume ($r_0 \le r \le r_\Sigma$).

\begin{figure*}[t]
\centering
\includegraphics[width=0.98\textwidth]{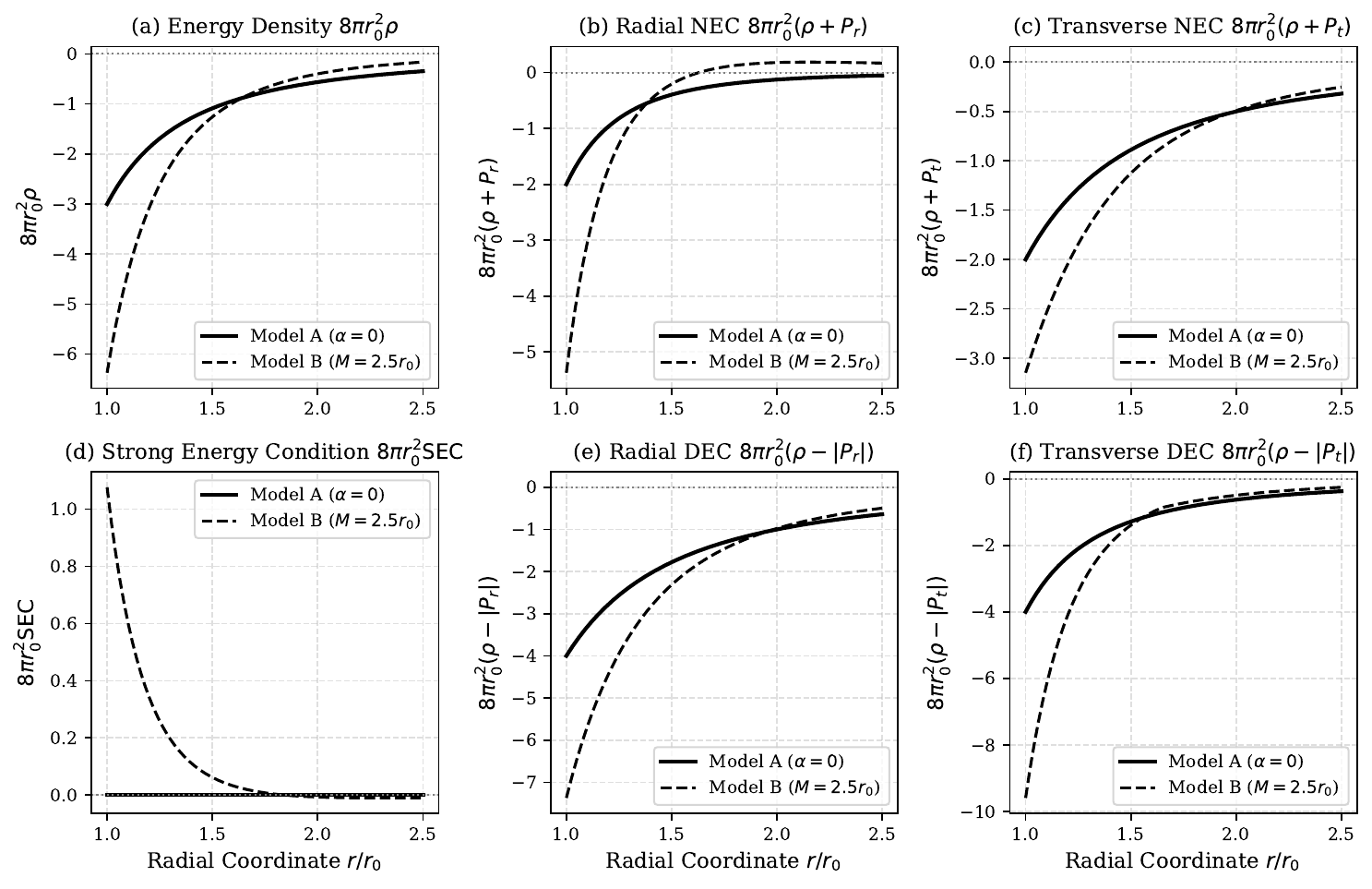}
\caption{2$\times$3 grid of energy condition profiles for Model A ($\alpha=0, \beta_A=r_0^2/r$, solid curve) and Model B (semiclassical Casimir source matched to exterior mass $M = 2.5 r_0$ with $\kappa \approx 6.37 r_0^2, \gamma \approx 0.20$, dashed curve): (a) Energy density $8\pi r_0^2 \rho$, (b) Radial NEC $8\pi r_0^2(\rho+P_r)$, (c) Transverse NEC $8\pi r_0^2(\rho+P_t)$, (d) Strong Energy Condition, (e) Radial DEC $8\pi r_0^2(\rho-|P_r|)$, and (f) Transverse DEC $8\pi r_0^2(\rho-|P_t|)$. Both models demonstrate intrinsic Null Energy Condition violation supporting the wormhole throat.}
\label{fig:energy_grid}
\end{figure*}

Figure \ref{fig:energy_grid} provides a detailed panel-by-panel evaluation of the six energy condition profiles across the interior volume ($1 \le r/r_0 \le 2.5$). In panel (a), the energy density $\rho(r)$ is strictly negative throughout the bulk for both models, showing the violation of the Weak Energy Condition. In panel (b), the radial Null Energy Condition is strictly negative at the throat $r = r_0$ for both geometries, as mandated by the flare-out theorem. However, while Model A remains negative throughout the cavity, the non-vanishing gravitational redshift in Model B ($\alpha' > 0$) supplies a positive contribution $\frac{2\alpha'}{r}(1 - \beta/r)$, restoring $\rho + P_r > 0$ away from the throat and confining radial NEC violation to a narrow throat neighborhood. In panel (c), the transverse Null Energy Condition $\rho + P_t$ remains strictly negative across the entire interior range for both configurations. Panel (d) shows that the Strong Energy Condition vanishes identically for Model A because the transverse pressure exactly offsets the radial tension ($P_{rA} + 2P_{tA} = -\rho_A$), whereas Model B crosses zero into positive territory at larger radii. Finally, panels (e) and (f) confirm that both radial and transverse Dominant Energy Conditions are violated everywhere. Rather than obscuring these violations, we emphasize that classical macroscopic matter cannot support these solutions. The persistent negativity of $\rho$ and $\rho + P_t$ suggests that, if physically realizable, such hyperbolic wormholes could only be interpreted as effective semiclassical configurations supported by quantum vacuum polarization states, where negative energy densities arise from curved-space boundary conditions or field-theoretic vacuum stress tensors.

\subsection{Exact Isometric 2D Catenoid Embedding Geometry}

To visualize the spatial geometry, we embed a two-dimensional spatial slice ($t = \text{const}, \theta = \theta_0$ with $\sinh\theta_0 = 1$) into three-dimensional flat cylindrical space ($ds^2 = dz^2 + dr^2 + r^2 d\phi^2$). Equating metric line elements yields the differential embedding relation:
\begin{equation}
dz^2 + dr^2 = \frac{dr^2}{1 - \frac{\beta_A(r)}{r}} \implies \frac{dz}{dr} = \pm \sqrt{\frac{\beta_A(r)/r}{1 - \beta_A(r)/r}}.
\end{equation}
For Model A, substituting $\beta_A(r) = r_0^2/r$ gives:
\begin{equation}
\frac{dz_A}{dr} = \pm \frac{r_0}{\sqrt{r^2 - r_0^2}}. \label{dz_dr_A_exact}
\end{equation}
Integrating Eq. (\ref{dz_dr_A_exact}) from the throat $r_0$ to an arbitrary radius $r$ yields the exact analytical embedding function:
\begin{equation}
z_A(r) = \pm r_0 \text{arcosh}\left(\frac{r}{r_0}\right) = \pm r_0 \ln\left( \frac{r}{r_0} + \sqrt{\frac{r^2}{r_0^2} - 1} \right). \label{z_A_closed_form}
\end{equation}
Inverting Eq. (\ref{z_A_closed_form}) provides the spatial cross-sectional profile:
\begin{equation}
r(z) = r_0 \cosh\left(\frac{z}{r_0}\right). \label{catenary_eq}
\end{equation}
Equation (\ref{catenary_eq}) is the exact equation of a catenoid of revolution. Varying the exterior mass $M$ sets the boundary junction radius $r_\Sigma(M)$, truncating the catenoid at height $z(r_\Sigma(M))$.

\begin{figure*}[t]
\centering
\includegraphics[width=0.98\textwidth]{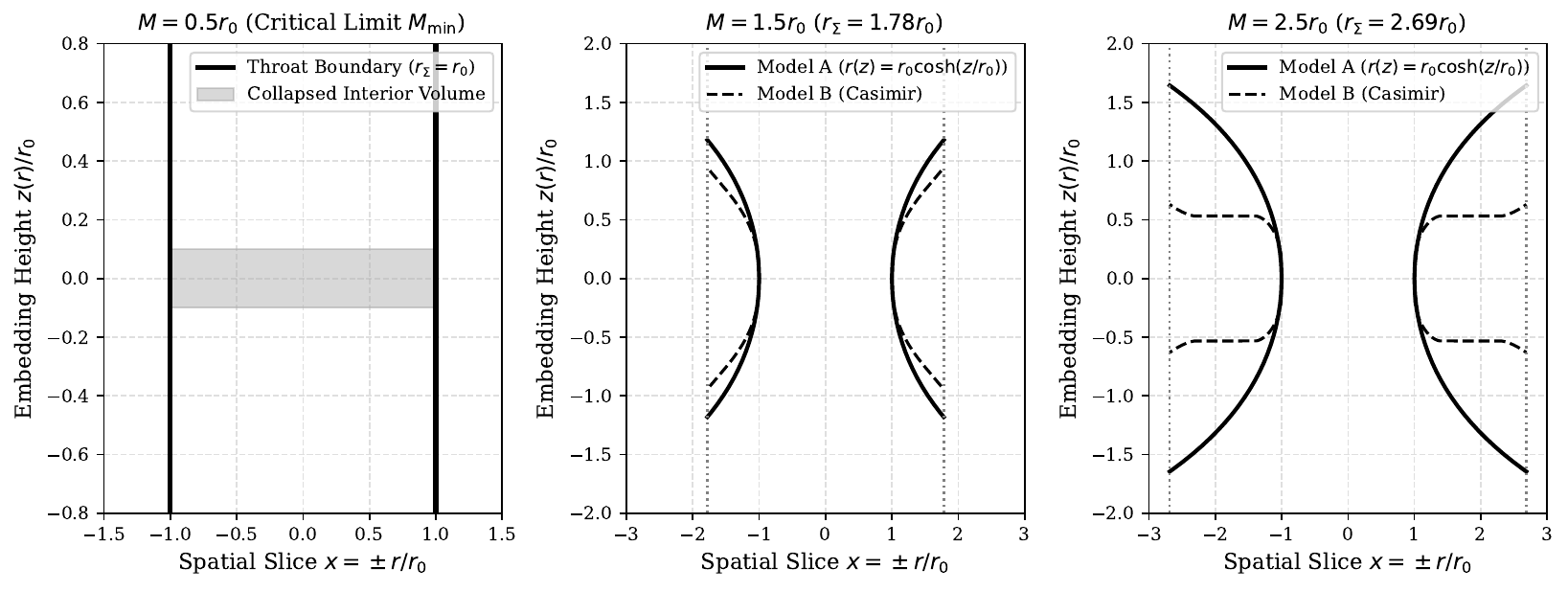}
\caption{Isometric two-dimensional catenoid embedding funnel profiles $z(r)/r_0$ versus spatial coordinate $x = \pm r/r_0$ for Model A (solid curves) and Model B (dashed curves) across three representative exterior mass parameters: $M = 0.5 r_0$ (left), $M = 1.5 r_0$ (center), and $M = 2.5 r_0$ (right). The left panel depicts the critical minimum mass threshold $M_{\text{min}} = \frac{1}{2}r_0$, where $r_\Sigma = r_0$ and the interior volume contracts to a boundary shell at the throat.}
\label{fig:embedding_multipanel}
\end{figure*}

Figure \ref{fig:embedding_multipanel} illustrates the embedding funnel across three mass regimes ($M = 0.5 r_0, 1.5 r_0, 2.5 r_0$). For Model A, the interior geometry forms an exact catenoid truncated at height $z(r_\Sigma(M))$. As $M$ increases from $0.5 r_0$ to $2.5 r_0$, the junction boundary $r_\Sigma(M)$ expands from $1.0 r_0$ to $2.69 r_0$, extending the vertical profile before matching to the boundary thin shell.

\subsection{Exterior Vacuum Matching \& Junction Radius}

At the boundary radius $r = r_\Sigma$, the interior geometry is matched to an exterior static Anti-Schwarzschild hyperbolic vacuum (\ref{hyperbolic_empty_metric}) of mass parameter $M > 0$:
\begin{equation}
ds_{\text{out}}^2 = -\left(\frac{2M}{r} - 1\right) dt_{\text{out}}^2 + \frac{dr^2}{\frac{2M}{r} - 1} + r^2 d\Omega_H^2,
\end{equation}
where $d\Omega_H^2 \equiv d\theta^2 + \sinh^2\theta \, d\phi^2$. This exterior vacuum is static and regular throughout the domain $r_\Sigma \le r < 2M$, where the temporal Killing vector remains timelike.

The boundary hypersurface $\Sigma$ ($r = r_\Sigma$) is a three-dimensional timelike manifold parameterized by intrinsic coordinates $y^a = (\tau, \theta, \phi)$, where $\tau$ denotes proper time measured by an observer co-moving with the shell. The intrinsic three-metric on $\Sigma$ takes the standard form:
\begin{equation} \label{h_ab_intrinsic}
ds_\Sigma^2 = -d\tau^2 + r_\Sigma^2 d\Omega_H^2.
\end{equation}
Equating Eq. (\ref{h_ab_intrinsic}) to the metric line elements pulled back from the interior ($g_{tt,\text{in}} = -1$) and exterior ($g_{tt,\text{out}} = -(2M/r_\Sigma - 1)$) with $dr = 0$ yields:
\begin{equation}
d\tau = dt_{\text{in}} = \sqrt{\frac{2M}{r_\Sigma} - 1} \, dt_{\text{out}}.
\end{equation}
This establishes that the First Fundamental Form ($h_{ab,\text{in}} = h_{ab,\text{out}}$) is satisfied identically for \emph{any} choice of junction radius $r_\Sigma$ via the standard gravitational redshift calibration $dt_{\text{in}} = \sqrt{2M/r_\Sigma - 1} \, dt_{\text{out}}$. 

The junction radius $r_\Sigma$ is determined instead by the Second Fundamental Form (extrinsic curvature). To ensure that the boundary thin shell carries vanishing surface mass density ($\sigma_A = 0$), the angular extrinsic curvature must be continuous across $\Sigma$:
\begin{equation}
[K^\theta_\theta] = 0 \iff K^\theta_{\theta,\text{in}} = K^\theta_{\theta,\text{out}},
\end{equation}
where $K^\theta_\theta = \frac{1}{r_\Sigma} n^r = \frac{1}{r_\Sigma}\sqrt{g^{rr}}$. Equating the radial metric components across $r = r_\Sigma$ gives:
\begin{equation}
1 - \frac{\beta_A(r_\Sigma)}{r_\Sigma} = \frac{2M}{r_\Sigma} - 1 \implies 1 - \frac{r_0^2}{r_\Sigma^2} = \frac{2M}{r_\Sigma} - 1. \label{matching_grr_exact}
\end{equation}
Rearranging Eq. (\ref{matching_grr_exact}) yields the quadratic algebraic equation $2 r_\Sigma^2 - 2M r_\Sigma - r_0^2 = 0$, whose unique positive physical root defines the junction radius:
\begin{equation}
r_\Sigma = \frac{M + \sqrt{M^2 + 2r_0^2}}{2}. \label{r_Sigma_exact}
\end{equation}
Evaluating Eq. (\ref{r_Sigma_exact}) at the two extreme geometric boundaries reveals fundamental physical constraints:
\begin{enumerate}
\item \emph{Throat Evaluation ($r_\Sigma \to r_0$):} At the wormhole throat, $f_{\text{in}}(r_0) = 1 - r_0^2/r_0^2 = 0$. Enforcing matching requires $f_{\text{out}}(r_0) = 2M/r_0 - 1 = 0$, which uniquely fixes $M = M_{\text{min}} = \frac{1}{2} r_0$. In this limit, the interior fluid volume contracts to zero thickness ($r_0 \le r \le r_\Sigma \to \emptyset$), and the total bulk exotic deficit vanishes ($\mathcal{I}_{\text{NEC}}^{\text{bulk}} = 0$).
\item \emph{Horizon Evaluation ($r_\Sigma \to r_H = 2M$):} In the exterior Anti-Schwarzschild geometry, the Killing horizon resides at $f_{\text{out}}(2M) = 0$. Matching at this horizon enforces $f_{\text{in}}(2M) = 1 - r_0^2/(4M^2) = 0$, which again yields $2M = r_0 \implies M = \frac{1}{2} r_0$. 
\end{enumerate}
Thus, the wormhole throat and the exterior Killing horizon coincide if and only if $M = M_{\text{min}} = \frac{1}{2} r_0$, where $r_{\text{throat}} = r_\Sigma = r_{\text{horizon}} = r_0 = 2M$. For all physical exterior masses $M > M_{\text{min}} = \frac{1}{2} r_0$, the junction radius strictly satisfies the spatial hierarchy:
\begin{equation} \label{spatial_hierarchy}
r_0 < r_\Sigma(M) < 2M \iff r_{\text{throat}} < r_\Sigma < r_{\text{horizon}}.
\end{equation}
This hierarchy guarantees that the boundary thin shell always resides strictly within the static domain ($r < 2M$) of the exterior spacetime, never crossing the horizon into the non-static cosmological regime.

\subsection{Lanczos-Israel Extrinsic Curvature \& Surface Stresses}

At $r = r_\Sigma$, the interior lapse $g_{tt,\text{in}} = -1$ matches the exterior lapse $g_{tt,\text{out}} = -(2M/r_\Sigma - 1) = -(1 - r_0^2/r_\Sigma^2)$ up to a constant rescaling of time coordinates $t_{\text{in}} = \sqrt{1 - r_0^2/r_\Sigma^2} \, t_{\text{out}}$. This matching produces a derivative jump across $\Sigma$:
\begin{equation}
\alpha_{\text{in}}'(r_\Sigma) = 0, \quad \alpha_{\text{out}}'(r_\Sigma) = -\frac{M}{r_\Sigma(2M - r_\Sigma)}.
\end{equation}
Applying the Lanczos-Israel formalism \cite{Israel, Darmois}, the surface stress-energy tensor $S^i_j = \text{diag}(-\sigma, p_{\text{surf}}, p_{\text{surf}})$ on the hypersurface $\Sigma$ is determined by the discontinuity in extrinsic curvature:
\begin{equation}
S^i_j = -\frac{1}{8\pi} \left( [K^i_j] - \delta^i_j [K] \right),
\end{equation}
where $[K^i_j] \equiv K^i_{j,\text{out}} - K^i_{j,\text{in}}$, and the outward unit normal vector pointing toward increasing $r$ is $n^\mu = \left(0, \sqrt{1 - \beta/r}, 0, 0\right)$.
Evaluating the angular extrinsic curvature component $K^\theta_\theta = \frac{1}{r} n^r = \frac{1}{r}\sqrt{1 - \beta/r}$ on both sides of $\Sigma$:
\begin{equation}
K^\theta_{\theta,\text{in}} = K^\theta_{\theta,\text{out}} = \frac{1}{r_\Sigma} \sqrt{1 - \frac{r_0^2}{r_\Sigma^2}} \implies [K^\theta_\theta] = 0.
\end{equation}
The temporal component $K^\tau_\tau = \alpha' n^r$ evaluates to:
\begin{align}
K^\tau_{\tau,\text{in}} &= 0, \\
K^\tau_{\tau,\text{out}} &= -\frac{M}{r_\Sigma^2 \sqrt{1 - \frac{r_0^2}{r_\Sigma^2}}} \implies [K^\tau_\tau] = -\frac{M}{r_\Sigma^2 \sqrt{1 - \frac{r_0^2}{r_\Sigma^2}}}.
\end{align}
The continuity of the angular extrinsic curvature, $[K^\theta_\theta] = 0$, confirms that the junction is geometrically smooth along spatial directions. Therefore, the entire discontinuity across the boundary hypersurface resides in the temporal component $[K^\tau_\tau] \neq 0$, which is generated by the non-vanishing lapse gradient of the exterior Anti-Schwarzschild geometry.

Because $[K^\theta_\theta] = 0$, the trace jump reduces to $[K] = [K^\tau_\tau]$, and the Lanczos-Israel surface stresses evaluate to:
\begin{align}
\sigma_A &= \frac{1}{8\pi}\left([K^\tau_\tau] - [K]\right) = 0, \label{sigma_A_exact} \\
\tau_A &\equiv -p_{\text{surf}} = -\frac{1}{8\pi}[K^\tau_\tau] = \frac{M}{8\pi r_\Sigma^2 \sqrt{1 - \frac{r_0^2}{r_\Sigma^2}}} > 0. \label{tau_A_exact}
\end{align}
Equation (\ref{sigma_A_exact}) demonstrates that the boundary thin shell carries zero surface mass density ($\sigma_A = 0$). The boundary functions purely as a surface-tension membrane ($\tau_A > 0$) exerting an inward mechanical tension that balances the bulk interior pressure against the exterior Anti-Schwarzschild vacuum.

It is crucial to clarify the behavior of the bulk fluid pressure at the boundary. Substituting the equilibrium relation $2r_\Sigma^2 - r_0^2 = 2Mr_\Sigma$ into the interior radial pressure profile (\ref{Pr_A_explicit}) gives:
\begin{align} \label{Pr_boundary_exact}
8\pi P_{rA}(r_\Sigma) &= \frac{2r_\Sigma^2 - r_0^2}{r_\Sigma^4} = \frac{2M}{r_\Sigma^3} > 0 \nonumber \\
&\implies P_{rA}(r_\Sigma) = \frac{M}{4\pi r_\Sigma^3} > 0.
\end{align}
The radial fluid pressure at the boundary does not vanish ($P_{rA}(r_\Sigma) \neq 0$). We explicitly caution against conflating thin-shell junction conditions with classical smooth stellar matching (e.g., the O'Brien-Synge or Lichnerowicz conditions for relativistic stars). In stellar interiors without surface layers, the radial pressure must vanish at the surface ($P_r = 0$) because the vacuum exterior cannot exert normal stress. In our thin-shell construction, the non-zero outward bulk pressure $P_{rA}(r_\Sigma) > 0$ is mechanically contained across $\Sigma$ by the inward surface tension $\tau_A > 0$ of the boundary membrane, in exact analogy with a relativistic soap film or pressurized balloon (see Appendix \ref{app:junction} for the formal momentum conservation balance).

Furthermore, Eq. (\ref{tau_A_exact}) reveals a singular gravitational divergence in the critical threshold limit. As $M \to M_{\text{min}} = \frac{1}{2}r_0$, the shell approaches the exterior Killing horizon ($r_\Sigma \to 2M$), where the exterior lapse vanishes ($f_{\text{out}}(r_\Sigma) \to 0$). Expanding $\tau_A$ in powers of $\epsilon = (M - M_{\text{min}})/M_{\text{min}}$ yields the leading asymptotic divergence:
\begin{equation} \label{tau_divergence}
\tau_A \approx \frac{\sqrt{6}}{32\pi r_0 \sqrt{\epsilon}} \propto \frac{1}{\sqrt{M - \frac{1}{2}r_0}} \longrightarrow +\infty.
\end{equation}
This divergence is the exact gravitational analog of the Buchdahl limit for incompressible stars and the horizon boundary limit in gravastars \cite{Mazur:2001fv}. Because the proper surface acceleration of a static observer diverges at a Killing horizon ($a^\mu a_\mu \propto 1/f_{\text{out}} \to \infty$), maintaining a stationary boundary membrane precisely at $r_\Sigma = 2M$ requires infinite tensile strength. Thus, $M_{\text{min}} = \frac{1}{2}r_0$ represents an open lower bound ($M > \frac{1}{2}r_0$); any physically realizable boundary shell endowed with finite tensile strength must reside strictly inside the static domain ($r_\Sigma < 2M$).

\begin{figure}[htbp]
\centering
\includegraphics[width=0.48\textwidth]{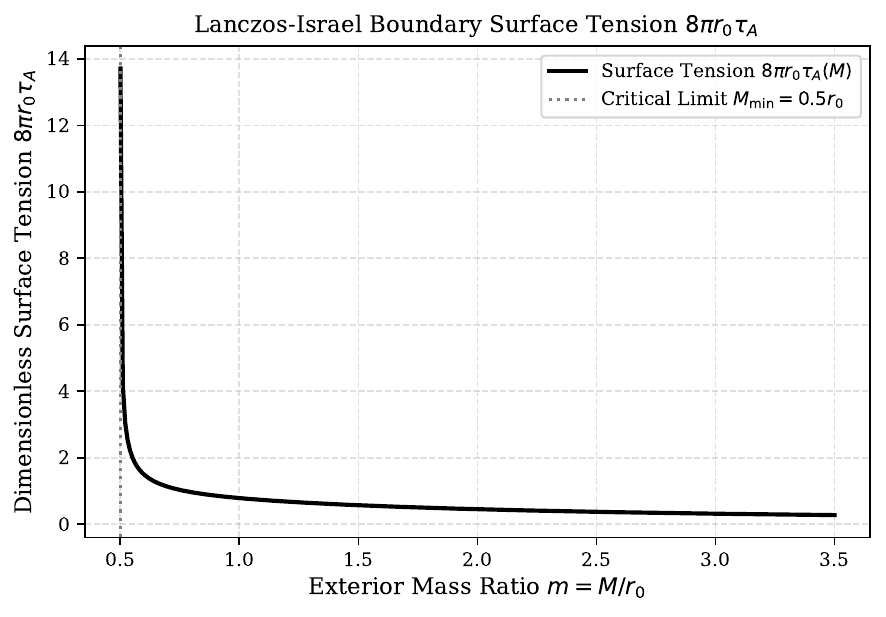}
\caption{Dimensionless Lanczos-Israel boundary surface tension $8\pi r_0 \tau_A$ on the thin shell $r = r_\Sigma$ for Model A plotted against the exterior mass ratio $m = M/r_0$. The surface tension remains strictly positive for all $M > M_{\text{min}}$ and diverges as $m \to 0.5^+$.}
\label{fig:tau_A}
\end{figure}

Figure \ref{fig:tau_A} illustrates the dimensionless boundary surface tension $8\pi r_0 \tau_A$ as a function of the exterior mass ratio $m = M/r_0$. The surface tension remains strictly positive for all physical masses $M > M_{\text{min}} = 0.5 r_0$. In standard spherically symmetric thin-shell wormholes, matching an interior throat to a positive-mass exterior vacuum inevitably requires an exotic thin shell endowed with negative surface energy density ($\sigma < 0$). By contrast, our hyperbolic configuration achieves junction equilibrium with vanishing surface density ($\sigma_A = 0$) and positive surface tension ($\tau_A > 0$). Mechanically, the thin shell acts as an ordinary relativistic membrane under tension (analogous to a domain wall or soap film) that contains the interior bulk pressure without introducing negative surface mass at the junction.

\subsection{Thin-Shell Linear Stability Analysis} \label{sec:stability}

To investigate the mechanical stability of the boundary shell against radial perturbations, we let the shell radius become dynamic, $a = a(\tau_{\text{shell}})$, where $\tau_{\text{shell}}$ denotes proper time on $\Sigma$. Following the general thin-shell formalism \cite{Visser1, Visser:1995cc, Forghani:2018uec}, the Lanczos-Israel radial equation of motion for an asymmetric junction takes the form:
\begin{equation} \label{dot_a_eq}
\dot{a}^2 + V(a) = 0,
\end{equation}
where $\dot{a} \equiv da/d\tau_{\text{shell}}$, and the effective potential $V(a)$ is given by:
\begin{align} \label{V_a_potential}
V(a) &= \frac{f_{\text{in}}(a) + f_{\text{out}}(a)}{2} \nonumber \\
&\quad - \frac{[f_{\text{out}}(a) - f_{\text{in}}(a)]^2}{64\pi^2 a^2 \sigma(a)^2} - 4\pi^2 a^2 \sigma(a)^2,
\end{align}
with $f_{\text{in}}(a) = 1 - r_0^2/a^2$ and $f_{\text{out}}(a) = 2M/a - 1$.

At static equilibrium ($a = r_\Sigma$), metric continuity gives $f_{\text{in}}(r_\Sigma) = f_{\text{out}}(r_\Sigma) = 1 - r_0^2/r_\Sigma^2$, while the surface density vanishes ($\sigma_A = 0$). Although the second term in Eq. (\ref{V_a_potential}) appears indeterminate, expanding around equilibrium via the surface conservation equation $\sigma' = -(2/a)(\sigma + p)$ with surface equation of state $p_{\text{surf}} = -\tau_A + \eta \, \sigma$ yields the exact linearized behavior:
\begin{align}
\sigma(a) &\approx \frac{2\tau_A}{r_\Sigma} (a - r_\Sigma), \\
\lim_{a \to r_\Sigma} \frac{f_{\text{out}}(a) - f_{\text{in}}(a)}{8\pi a \sigma(a)} &= -\sqrt{f(r_\Sigma)}.
\end{align}
Substituting this limit into Eq. (\ref{V_a_potential}) confirms that the effective potential and its first derivative satisfy the required equilibrium conditions:
\begin{equation}
V(r_\Sigma) = 0, \quad V'(r_\Sigma) = 0.
\end{equation}
Evaluating the second derivative $V''(r_\Sigma)$ establishes the condition for stable linear radial oscillations ($V''(r_\Sigma) > 0$). In terms of the surface sound speed parameter $\eta \equiv d\tau/d\sigma = \beta_s^2$, the stability criterion yields:
\begin{equation} \label{eta_crit_exact}
\eta > \eta_{\text{crit}} \equiv \frac{r_0^2 \left(\frac{3}{2} r_\Sigma - 1\right)}{r_\Sigma^2 + r_0^2}.
\end{equation}
This condition reveals that dynamic radial stability does not require exotic surface dynamics. Rather, conventional surface matter possessing a positive adiabatic sound speed can sustain stable harmonic oscillations around the equilibrium radius.

\begin{figure}[htbp]
\centering
\includegraphics[width=0.48\textwidth]{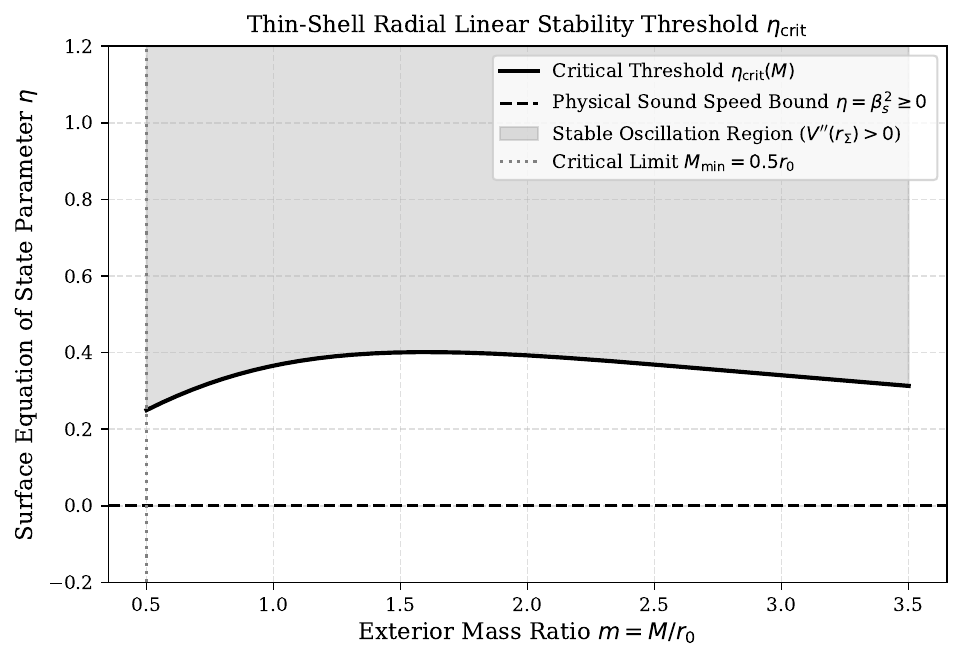}
\caption{Thin-shell linear stability region for Model A in the $(\eta, M/r_0)$ parameter space. The solid curve marks the analytical threshold $\eta_{\text{crit}}(M)$. The shaded region represents stable radial oscillations ($V''(r_\Sigma) > 0$).}
\label{fig:stability}
\end{figure}

Figure \ref{fig:stability} maps the thin-shell linear stability domain in the $(\eta, M/r_0)$ parameter space. The solid black curve marks the analytical stability threshold $\eta_{\text{crit}}(M) = \frac{r_0^2(1.5 r_\Sigma - 1)}{r_\Sigma^2 + r_0^2}$. For surface fluids whose sound speed parameter $\eta = \beta_s^2$ lies above this threshold (shaded region), the effective potential exhibits a local minimum ($V''(r_\Sigma) > 0$), so that small radial perturbations induce stable harmonic oscillations rather than runaway collapse or expansion. As the exterior mass ratio $m$ increases from the critical threshold $m_{\text{min}} = 0.5$ toward astrophysical values ($m \gtrsim 1.5$), the critical threshold $\eta_{\text{crit}}$ remains well below unity ($\eta_{\text{crit}} \approx 0.3 - 0.4$), showing that mechanical stability is fully compatible with causal surface equations of state ($0 \le \beta_s^2 \le 1$).

\subsection{Exact Bulk Exotic Matter Deficit Measure} \label{sec:exotic_volume}

To quantify the total integrated amount of Null Energy Condition violating matter supporting the wormhole, Visser et al. \cite{Visser3} introduced the bulk exotic matter deficit integral:
\begin{equation} \label{I_NEC_def}
\mathcal{I}_{\text{NEC}}^{\text{bulk}} \equiv \int_{r_0}^{r_\Sigma} |\rho + P_r| \sqrt{g^{(3)}} \, dr \, d\theta \, d\phi,
\end{equation}
where $\sqrt{g^{(3)}} = \frac{r^2 \sinh\theta}{\sqrt{1 - \beta(r)/r}}$ is the spatial metric volume element for $H^2$ geometry. Evaluating Eq. (\ref{I_NEC_def}) across the interior core ($r_0 \le r \le r_\Sigma$) for Model A, where $8\pi|\rho_A + P_{rA}| = 2r_0^2/r^4$, yields the analytical integral:
\begin{align} \label{I_NEC_bulk_exact}
\mathcal{I}_{\text{NEC}}^{\text{bulk}} &= \Omega_H \int_{r_0}^{r_\Sigma} \frac{2 r_0^2}{8\pi r^4} \frac{r^2}{\sqrt{1 - \frac{r_0^2}{r^2}}} \, dr \nonumber \\
&= \frac{\Omega_H \, r_0}{4\pi} \arccos\left(\frac{r_0}{r_\Sigma}\right),
\end{align}
where $\Omega_H \equiv \int \sinh\theta \, d\theta \, d\phi$ denotes the angular factor of the hyperbolic two-dimensional section.

Substituting the exact junction radius $r_\Sigma(M) = \frac{1}{2}(M + \sqrt{M^2 + 2r_0^2})$ into Eq. (\ref{I_NEC_bulk_exact}) gives:
\begin{equation} \label{I_NEC_bulk_M}
\mathcal{I}_{\text{NEC}}^{\text{bulk}}(M) = \frac{\Omega_H \, r_0}{4\pi} \arccos\left(\frac{2 r_0}{M + \sqrt{M^2 + 2r_0^2}}\right).
\end{equation}
Equation (\ref{I_NEC_bulk_M}) reveals two central physical bounds. First, as $M \to M_{\text{min}} = \frac{1}{2} r_0$, the junction radius approaches the throat ($r_\Sigma \to r_0$), causing $\arccos(1) = 0$. Thus, $\mathcal{I}_{\text{NEC}}^{\text{bulk}}(M_{\text{min}}) = 0$: the bulk exotic matter deficit vanishes completely as the interior domain contracts to the boundary shell. Second, for large exterior masses ($M \gg r_0$), $r_\Sigma \to \infty$ and $\mathcal{I}_{\text{NEC}}^{\text{bulk}}$ approaches a finite asymptotic upper bound:
\begin{equation}
\lim_{M \to \infty} \mathcal{I}_{\text{NEC}}^{\text{bulk}}(M) = \frac{\Omega_H \, r_0}{8}.
\end{equation}
This saturation property demonstrates that even when the exterior mass parameter is scaled up indefinitely, the total exotic stress required to maintain the wormhole throat remains strictly finite and geometrically bounded by the throat scale.

\begin{figure}[htbp]
\centering
\includegraphics[width=0.48\textwidth]{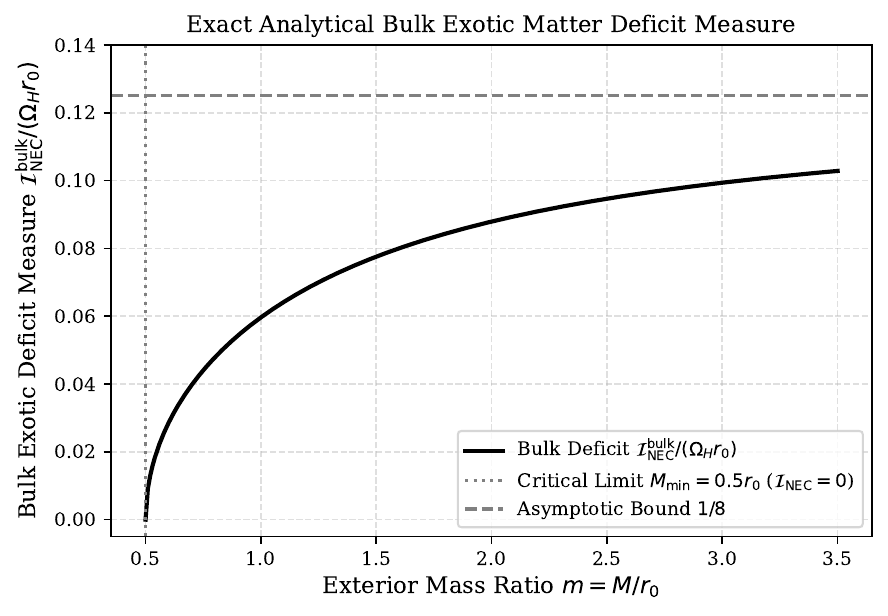}
\caption{Dimensionless bulk exotic matter deficit measure $\mathcal{I}_{\text{NEC}}^{\text{bulk}} / (\Omega_H r_0) = \frac{1}{4\pi}\arccos(r_0/r_\Sigma)$ plotted against the exterior mass ratio $m = M/r_0$. The deficit vanishes at the critical mass threshold $M_{\text{min}} = 0.5 r_0$ and approaches the finite asymptotic bound $1/8$.}
\label{fig:exotic_volume}
\end{figure}

Figure \ref{fig:exotic_volume} plots the normalized bulk Null Energy Condition deficit measure $\mathcal{I}_{\text{NEC}}^{\text{bulk}} / (\Omega_H r_0) = \frac{1}{4\pi}\arccos(r_0/r_\Sigma)$ as a function of the exterior mass ratio $m = M/r_0$. In standard Morris-Thorne wormholes without boundary shells, the volume integral of NEC violation typically diverges unless artificially truncated. In our framework, the thin-shell junction naturally bounds the exotic core within $r \le r_\Sigma(M)$. At the critical minimum mass threshold $M_{\text{min}} = 0.5 r_0$, the junction shell collapses onto the throat ($r_\Sigma = r_0$), driving the bulk exotic deficit to zero ($\mathcal{I}_{\text{NEC}}^{\text{bulk}} = 0$). As the exterior mass parameter increases, the exotic deficit rises monotonically but remains strictly bounded by the finite asymptotic upper limit $\lim_{m \to \infty} \mathcal{I}_{\text{NEC}}^{\text{bulk}} / (\Omega_H r_0) = 1/8 = 0.125$, indicated by the horizontal dashed line. This confirms that the total amount of exotic matter required to support the hyperbolic catenoid geometry is mathematically bounded across all possible astrophysical mass scales.

\section{Model B: Semiclassical Quantum Casimir Wormhole with Non-Zero Redshift} \label{sec:model_B}

To demonstrate that hyperbolic thin-shell matching is not restricted to Zero-Tidal-Force spacetimes, we develop Model B by introducing a non-vanishing, spatially varying redshift function:
\begin{equation}
\alpha_B(r) = -\frac{\gamma r_0}{r} \quad (\gamma > 0), \label{alpha_B_general}
\end{equation}
where $\gamma$ is a dimensionless redshift parameter.

The interior matter source is motivated by a microscopic quantum Casimir vacuum energy density in curved wormhole spacetimes \cite{garattini2019casimir, Sorge:2019kuh, Santos:2020taq, Mehdizadeh:2024oyd}:
\begin{equation}
\rho_B(r) = -\frac{\kappa}{8\pi r^4} \quad (\kappa > 0), \label{rho_B}
\end{equation}
where $\kappa$ characterizes the effective coupling strength of the quantum vacuum stress tensor. Integrating field equation (\ref{EFE_rho}) for energy density (\ref{rho_B}) subject to the throat boundary condition $\beta_B(r_0) = r_0$ yields the exact shape function:
\begin{equation}
\beta_B(r) = 2r - r_0 - \kappa \left( \frac{1}{r_0} - \frac{1}{r} \right). \label{beta_B_exact}
\end{equation}
Evaluating the flare-out condition at the throat ($\beta_B'(r_0) = 2 - \kappa/r_0^2 < 1$) requires the quantum coupling parameter to satisfy $\kappa > r_0^2$.

Factoring the radial metric coefficient $f_B(r) \equiv 1 - \beta_B(r)/r$ yields:
\begin{equation} \label{f_B_factorized}
f_B(r) = 1 - \frac{\beta_B(r)}{r} = \frac{(r - r_0)\left(\frac{\kappa}{r_0} - r\right)}{r^2}.
\end{equation}
Equation (\ref{f_B_factorized}) shows that $f_B(r)$ possesses two roots: the wormhole throat at $r = r_0$, and an upper turning-point root at $r_{\text{max}} = \kappa/r_0$. Because $\kappa > r_0^2$ by the flare-out condition, $r_{\text{max}} > r_0$. In the open domain $r \in (r_0, r_{\text{max}})$, $f_B(r) > 0$ preserves the standard Lorentzian signature $(-, +, +, +)$. For $r > r_{\text{max}}$, however, $f_B(r) < 0$, which would induce an unphysical metric signature inversion. Therefore, Model B cannot represent an asymptotically extended wormhole; it is a cavity-bounded solution that requires a boundary truncation at some radius $r_\Sigma < r_{\text{max}}$.

Now, substituting $\alpha_B(r)$ and $\beta_B(r)$ into field equations (\ref{EFE_Pr})--(\ref{EFE_Pt}) yields the explicit interior pressure profiles:
\begin{align}
8\pi P_{rB}(r) &= \frac{2\gamma r_0}{r^3}\left(1 - \frac{\beta_B(r)}{r}\right) + \frac{2r - \beta_B(r)}{r^3}, \label{Pr_B_general} \\
8\pi P_{tB}(r) &= \left(1 - \frac{\beta_B(r)}{r}\right)\left[\frac{\gamma^2 r_0^2 - 2\gamma r_0 r}{r^4} + \frac{\gamma r_0}{r^3}\right] \nonumber \\
&\quad - \frac{\beta_B' r - \beta_B}{2r^2}\left(\frac{\gamma r_0}{r^2} + \frac{1}{r}\right). \label{Pt_B_general}
\end{align}
Matching the interior radial metric $1 - \beta_B(r_\Sigma)/r_\Sigma$ continuously to the exterior vacuum lapse $g_{rr,\text{out}}^{-1}(r_\Sigma) = 2M/r_\Sigma - 1$ enforces $[K^\theta_\theta] = 0$, so that Model B also features a boundary shell with vanishing surface mass density ($\sigma_B = 0$). This matching condition relates the quantum coupling parameter $\kappa$ to the junction radius:
\begin{equation} \label{kappa_matching_exact}
\kappa(r_\Sigma, M, r_0) = \frac{r_0 \, r_\Sigma (2M - r_0)}{r_\Sigma - r_0} > 0.
\end{equation}
In addition, matching the interior temporal lapse $e^{2\alpha_B(r_\Sigma)} = e^{-2\gamma r_0 / r_\Sigma}$ continuously to the exterior vacuum lapse $g_{tt,\text{out}}(r_\Sigma) = 2M/r_\Sigma - 1$ without rescaling coordinate times ($t_{\text{in}} \equiv t_{\text{out}}$) uniquely fixes the redshift parameter:
\begin{equation} \label{gamma_matching_exact}
\gamma(r_\Sigma, M, r_0) = -\frac{r_\Sigma}{2 r_0} \ln\left(\frac{2M}{r_\Sigma} - 1\right).
\end{equation}
Equations (\ref{kappa_matching_exact}) and (\ref{gamma_matching_exact}) constitute two algebraic junction constraints for three variables $(\kappa, \gamma, r_\Sigma)$ at fixed exterior mass $M$ and throat $r_0$. Thus, Model B forms an open one-parameter family of solutions parameterized by the junction radius $r_\Sigma \in (r_0, 2M)$ (or equivalently by $\kappa > r_0^2$).

For any physical choice of junction radius within the horizon $r_0 < r_\Sigma < 2M$, substituting Eq. (\ref{kappa_matching_exact}) into the upper turning-point root $r_{\text{max}} = \kappa/r_0$ establishes the difference:
\begin{equation} \label{r_max_hierarchy}
r_{\text{max}} - 2M = \frac{r_\Sigma(2M - r_0)}{r_\Sigma - r_0} - 2M = \frac{r_0(2M - r_\Sigma)}{r_\Sigma - r_0} > 0.
\end{equation}
Because both $2M - r_\Sigma > 0$ and $r_\Sigma - r_0 > 0$, Eq. (\ref{r_max_hierarchy}) proves that $r_{\text{max}} > 2M > r_\Sigma$. Thus, the physical geometry satisfies the strict universal hierarchy:
\begin{equation} \label{universal_hierarchy}
r_0 < r_\Sigma < 2M < r_{\text{max}} = \frac{\kappa}{r_0}.
\end{equation}
Hierarchy (\ref{universal_hierarchy}) guarantees that the boundary shell $\Sigma$ truncates the interior geometry strictly inside both the exterior coordinate horizon and the metric inversion radius $r_{\text{max}}$, keeping the physical interior cavity $r \in [r_0, r_\Sigma]$ strictly Lorentzian and singularity-free for every member of the one-parameter family. The flare-out condition is likewise unconditionally preserved:
\begin{equation}
\kappa - r_0^2 = \frac{r_0 \left[ (r_\Sigma - r_0)^2 + 2(2M - r_\Sigma)r_\Sigma \right]}{r_\Sigma - r_0} > 0.
\end{equation}

To perform an exact, equal-radius comparative analysis between Model A and Model B, we select the canonical benchmark member of the one-parameter family by fixing $r_\Sigma$ to the equilibrium radius of Model A:
\begin{equation} \label{r_Sigma_benchmark}
r_\Sigma(M) = \frac{1}{2}\left(M + \sqrt{M^2 + 2r_0^2}\right).
\end{equation}
Under benchmark choice (\ref{r_Sigma_benchmark}), the boundary cavity radius of Model B coincides with that of Model A, so that $\beta_B(r_\Sigma) = \beta_A(r_\Sigma) = r_0^2/r_\Sigma$. The coupling parameter then scales with the exterior mass as $\kappa(M) = r_0^2 \frac{(m + \sqrt{m^2+2})(2m - 1)}{m + \sqrt{m^2+2} - 2}$ (with $m = M/r_0$), characterizing $\kappa$ as an effective macroscopic backreaction parameter of the cavity rather than an invariant microscopic constant. Since $M < r_\Sigma < 2M$, the argument of the logarithm in Eq. (\ref{gamma_matching_exact}) satisfies $0 < 2M/r_\Sigma - 1 < 1$, which ensures that $\gamma > 0$ for all physical exterior masses $M > \frac{1}{2}r_0$.

\begin{figure}[t]
\centering
\includegraphics[width=0.48\textwidth]{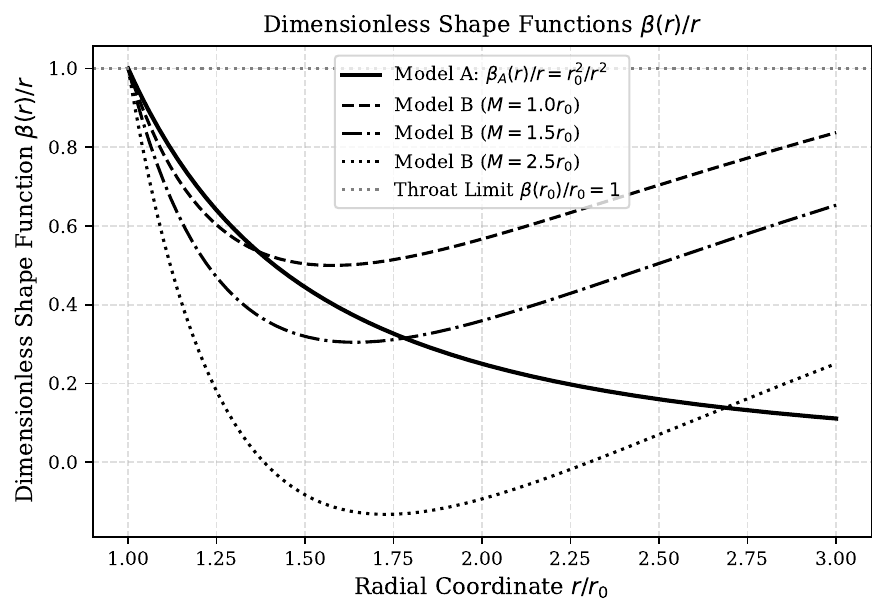}
\caption{Dimensionless shape functions $\beta(r)/r$ for Model A ($\beta_A = r_0^2/r$) and Model B (Casimir-sourced $\beta_B$) across representative exterior masses $M$. Both profiles satisfy $\beta(r_0)/r_0 = 1$ and obey the flare-out criterion $\beta'(r_0) < 1$.}
\label{fig:shape_AB}
\end{figure}

Figure \ref{fig:shape_AB} compares the dimensionless shape functions for Model A and Model B, showing regular geometric behavior throughout the interior.

Although the temporal metric component $g_{tt}$ is continuous across $\Sigma$, its normal derivative exhibits a finite discontinuity:
\begin{align}
\alpha_B'(r_\Sigma) &= -\frac{1}{2r_\Sigma}\ln\left(\frac{2M}{r_\Sigma} - 1\right), \\
\alpha_{\text{out}}'(r_\Sigma) &= -\frac{M}{r_\Sigma(2M - r_\Sigma)}.
\end{align}
This derivative jump generates a non-vanishing temporal extrinsic curvature jump $[K^\tau_\tau] = \sqrt{2M/r_\Sigma - 1} \, [\alpha'] \neq 0$. Model B is therefore likewise supported by a pure surface-tension boundary membrane with vanishing surface mass density ($\sigma_B = 0$) and strictly positive surface tension:
\begin{equation} \label{tau_B_exact}
\tau_B = \frac{\sqrt{\frac{2M}{r_\Sigma} - 1}}{8\pi r_\Sigma} \left[ \frac{M}{2M - r_\Sigma} - \frac{1}{2} \ln\left(\frac{2M}{r_\Sigma} - 1\right) \right] > 0.
\end{equation}
Both terms inside the brackets of Eq. (\ref{tau_B_exact}) are strictly positive throughout $M < r_\Sigma < 2M$, showing that Model B achieves stable junction equilibrium via inward membrane tension containing the interior Casimir fluid pressure.

Unlike Model A, geodesic observers traveling through Model B experience non-zero radial tidal accelerations:
\begin{align} \label{R_r_trt_B}
a_{\text{tidal}}(r) &= R^r_{trt} = \left(1 - \frac{\beta_B(r)}{r}\right) \left[ \alpha_B'' + (\alpha_B')^2 \right] \nonumber \\
&\quad - \frac{\beta_B' r - \beta_B}{2r^2} \alpha_B'.
\end{align}
Evaluating Eq. (\ref{R_r_trt_B}) at the throat yields:
\begin{equation} \label{a_tidal_throat}
a_{\text{tidal}}(r_0) = \frac{\gamma (\kappa - r_0^2)}{2 r_0^4} > 0.
\end{equation}
Because flare-out enforces $\kappa > r_0^2$ and $\gamma > 0$, the throat tidal force is strictly positive, producing an outward radial stretching on infalling observers. When $\gamma \to 0$, Model B smoothly recovers the Zero-Tidal-Force geometry of Model A.

\section{Geodesic Traversability \& Exact Proper Transit Time} \label{sec:geodesics}

For radial geodesics ($u^\theta = u^\phi = 0$) with conserved energy per unit mass $E = e^{2\alpha(r)} \frac{dt}{d\tau}$, 4-velocity normalization $u^\mu u_\mu = -1$ yields the radial equation of motion:
\begin{equation} \label{geodesic_radial_exact}
\left(\frac{dr}{d\tau}\right)^2 = \left(1 - \frac{\beta(r)}{r}\right) \left( E^2 e^{-2\alpha(r)} - 1 \right).
\end{equation}
For radial trajectories in Model A ($\alpha = 0$), the coordinate velocity $v(r) \equiv \frac{dr}{dt} = \frac{dr/d\tau}{dt/d\tau}$ evaluates to:
\begin{equation} \label{v_coord_exact}
v(r) = \sqrt{1 - \frac{1}{E^2}} \sqrt{1 - \frac{r_0^2}{r^2}}.
\end{equation}
Equation (\ref{v_coord_exact}) shows that the coordinate speed is strictly subluminal ($v(r) < 1$) throughout $r > r_0$, vanishing smoothly at the throat ($v(r_0) = 0$).

Integrating proper time $\tau$ along the radial trajectory from the outer boundary $r = +r_\Sigma$ through the throat $r_0$ to the opposite boundary $r = -r_\Sigma$ yields the total two-way proper transit time:
\begin{equation} \label{tau_transit_integral}
\Delta \tau_{\text{transit}}(E, m) = \frac{2}{c \sqrt{E^2 - 1}} \int_{r_0}^{r_\Sigma(m)} \frac{r \, dr}{\sqrt{r^2 - r_0^2}},
\end{equation}
where $m = M/r_0$ is the exterior mass ratio. Evaluating integral (\ref{tau_transit_integral}) analytically gives:
\begin{align} \label{tau_transit_closed_form}
\Delta \tau_{\text{transit}}(E, m) &= \frac{2 \sqrt{r_\Sigma^2(m) - r_0^2}}{c \sqrt{E^2 - 1}} \nonumber \\
&= \frac{2 r_0}{c \sqrt{E^2 - 1}} \sqrt{\frac{m^2 + m\sqrt{m^2+2} - 1}{2}}.
\end{align}
Analyzing Eq. (\ref{tau_transit_closed_form}) reveals key dynamical characteristics. First, physical traversability requires conserved energy $E > 1$, corresponding to a non-zero initial radial inward velocity at the boundary $r = r_\Sigma$. As $E \to 1^+$, the transit time diverges as $(E^2 - 1)^{-1/2}$, reflecting the fact that a test particle starting from rest at the boundary cannot traverse the interior in finite proper time without initial radial momentum. For highly relativistic travelers ($E \gg 1$), the transit duration decays inversely as $1/E$. Second, in the critical mass limit ($m \to m_{\text{min}} = 0.5$), the junction radius approaches the throat ($r_\Sigma \to r_0$), causing $\sqrt{r_\Sigma^2 - r_0^2} \to 0$ and rendering the traversal across the collapsed interior instantaneous.

\begin{figure*}[t]
\centering
\includegraphics[width=0.98\textwidth]{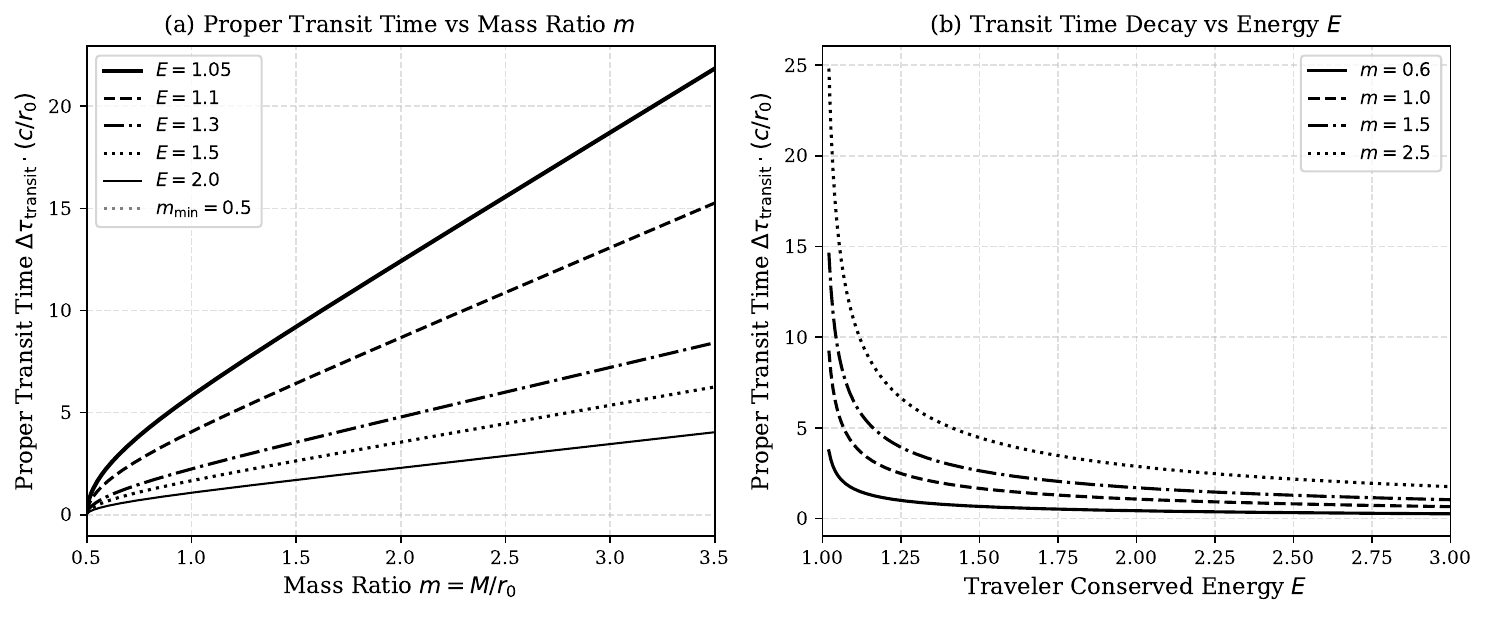}
\caption{(a) Normalized proper transit time $\Delta \tau_{\text{transit}} \cdot (c/r_0)$ plotted against exterior mass ratio $m = M/r_0$ for conserved traveler energies $E > 1$. (b) Proper transit time decay plotted against conserved traveler energy $E$ for representative mass ratios $m$.}
\label{fig:transit_time}
\end{figure*}

Figure \ref{fig:transit_time} illustrates the behavior of proper transit times through the catenoid core. In panel (a), the proper transit duration $\Delta \tau_{\text{transit}} \cdot (c/r_0)$ is plotted against the exterior mass ratio $m = M/r_0$ for representative conserved energy levels $E > 1$. As the exterior mass increases, the junction radius $r_\Sigma$ expands, lengthening the proper spatial distance through the catenoid and leading to a monotonic increase in transit duration. In the critical mass limit $m \to 0.5$, all curves converge continuously to zero as the interior fluid domain contracts onto the throat. In panel (b), the transit duration is displayed as a function of the conserved traveler energy $E$ for fixed mass ratios. As $E \to 1^+$, the transit time diverges asymptotically, showing that an infalling traveler entering with zero kinetic energy cannot cross the throat in finite proper time. Conversely, for relativistic energies ($E \gtrsim 2$), the transit duration drops steeply according to the $(E^2 - 1)^{-1/2}$ scaling, yielding rapid, subluminal traversal across the catenoid interior.

\section{Theoretical Discussion \& Comparative Synthesis} \label{sec:conclusions}

It is instructive to contrast the results obtained here with earlier constructions of hyperbolic wormholes. In Ref. \cite{Avalos:2022tqg}, static hyperbolic wormholes were matched smoothly to an exterior vacuum across a Darmois boundary without surface layers ($\sigma = 0, \tau = 0$). While mathematically elegant, enforcing Darmois boundary matching required the interior fluid to possess negative energy density throughout the volume without providing an analytical bound or minimization mechanism for the exotic matter sector.

\begin{table}[t]
\caption{Comparison of boundary matching configurations for hyperbolic $H^2$ wormholes. The three shell rows refer to Model A with the tension shell at $r_\Sigma = r_\Sigma^{0}(M)$, the positive-density shell at $r_\Sigma^{0} < r_\Sigma < 2M$, and a dust shell ($p_{\text{surf}} = 0$) excluded by $[K^\theta_\theta] = -[K^\tau_\tau] > 0 \Rightarrow \sigma < 0$.}
\label{tab:matching_spectrum}
\begin{ruledtabular}
\begin{tabular}{lcccc}
Configuration & $\rho_{\text{bulk}}$ & $\sigma_{\text{shell}}$ & $\tau_{\text{shell}}$ & $\mathcal{I}_{\text{NEC}}^{\text{bulk}}$ \\
\hline
Darmois, Ref.~\cite{Avalos:2022tqg} & $< 0$ & $0$ & $0$ & Not reported \\
Tension shell & $< 0$ & $0$ & $> 0$ & $< \Omega_H r_0/8$ \\
Positive-density shell & $< 0$ & $> 0$ & $> 0$ & $< \Omega_H r_0/8$ \\
Dust shell & $< 0$ & $> 0$ & $0$ & Excluded ($\sigma<0$) \\
\end{tabular}
\end{ruledtabular}
\end{table}

As summarized in Table \ref{tab:matching_spectrum}, the character of the boundary shell is controlled by the junction radius $r_\Sigma$. For Model A ($\alpha_{\text{in}}' = 0$) the temporal jump is fixed by the exterior lapse gradient, $[K^\tau_\tau] = -M/(r_\Sigma^2\sqrt{f_{\text{out}}}) < 0$ for every $r_0 < r_\Sigma < 2M$, while $\sigma = -[K^\theta_\theta]/4\pi$ and $p_{\text{surf}} = ([K^\tau_\tau] + [K^\theta_\theta])/8\pi$. Using $f_{\text{out}} - f_{\text{in}} = -(2r_\Sigma^2 - 2Mr_\Sigma - r_0^2)/r_\Sigma^2$, three cases follow. First, $\sigma = 0$ holds only at $r_\Sigma = r_\Sigma^{0}(M)$ of Eq. (\ref{r_Sigma_exact}), where the shell carries vanishing surface mass density and strictly positive surface tension ($\tau_A > 0$). It behaves as a relativistic soap film or domain wall under tension, mechanically containing the interior pressure. Second, $\sigma > 0$ holds if and only if $r_\Sigma^{0}(M) < r_\Sigma < 2M$; there $[K^\theta_\theta] < 0$ and therefore $p_{\text{surf}} < 0$, so a positive-density shell is also under tension. Third, a dust shell ($\sigma > 0$, $p_{\text{surf}} = 0$) would require $[K^\theta_\theta] = -[K^\tau_\tau] = M/(r_\Sigma^2\sqrt{f_{\text{out}}}) > 0$, which implies $\sigma < 0$. Hence no dust shell exists for Model A. Its existence would require a non-vanishing interior redshift gradient, $\alpha_{\text{in}}'\sqrt{f_{\text{in}}} < \alpha_{\text{out}}'\sqrt{f_{\text{out}}} < 0$, which is a different interior model. A numerical scan for $M/r_0 \in \{0.51, 0.6, 0.8, 1, 1.5, 2.5, 5, 20\}$ confirms these statements: every root of $p_{\text{surf}} = 0$ lies at $r_\Sigma < r_\Sigma^{0}$ with $\sigma < 0$. In all cases the bulk deficit integral $\mathcal{I}_{\text{NEC}}^{\text{bulk}} = \frac{\Omega_H r_0}{4\pi}\arccos(r_0/r_\Sigma)$ is strictly bounded by $\frac{\Omega_H r_0}{8}$, because the interior is fixed by $\beta_A$ and the shell only selects $r_\Sigma$. The bound is therefore a property of the shape function, not of the shell type, and the deficit vanishes at the minimum mass threshold $M_{\text{min}} = \frac{1}{2}r_0$. The Darmois row reports the properties stated in Ref.~\cite{Avalos:2022tqg}, without independent verification here.

Beyond mathematical tractability, hyperbolic spatial geometries ($H^2$) exhibit distinct theoretical properties that make them instructive frameworks for studying regular, horizonless gravitational configurations.

First, negative Gaussian curvature ($K = -1/r^2$) acts as an effective repulsive geometric source. In standard spherical symmetry ($S^2, K = +1/r^2$), spatial curvature contributes attractively to gravitational focusing in the Raychaudhuri equation. In hyperbolic symmetry, the negative curvature contributes with the opposite sign, supplying a natural geometric repulsion that assists in holding the throat open without resorting to ad-hoc modifications of the gravitational action.

Second, hyperbolic geometry provides a natural geometric container for semiclassical quantum vacuum stress tensors. In quantum field theory on curved spacetimes, renormalized vacuum expectation values $\langle T_{\mu\nu} \rangle_{\text{ren}}$ (such as Casimir energies or conformal field theory vacuum states) routinely develop negative local energy densities on negatively curved manifolds. Matching an interior quantum vacuum to an exterior hyperbolic vacuum provides a self-consistent bridge between semiclassical quantum matter and classical spacetime geometry.

Third, the Anti-Schwarzschild hyperbolic vacuum exhibits a timelike Killing vector field $\partial_t$ for $r < 2M$. In standard Schwarzschild geometry, $\partial_t$ becomes spacelike inside the event horizon, directing all causal geodesics inexorably toward the central singularity at $r = 0$. In line element (\ref{hyperbolic_empty_metric}), by contrast, $\partial_t$ remains timelike throughout the interior cavity $r < 2M$, so that static, horizonless equilibria can exist within this domain. Replacing the singular region with a traversable wormhole core yields a geodesically complete cavity model.

Fourth, two-dimensional hyperbolic spaces admit rich topological structures through discrete group quotients. While uncompactified $H^2$ slices possess infinite area $\Omega_H \to \infty$, taking the quotient $H^2/\Gamma$ under a discrete Fuchsian subgroup $\Gamma \subset \text{PSL}(2, \mathbb{R})$ compactifies the spatial section into a closed, finite-area Riemann surface of genus $g \ge 2$. This topological compactification directly connects hyperbolic wormholes to modern developments in topological black holes, higher-genus gravitational instantons, and the holographic ER=EPR framework.

\subsection{Physical Limitations, Caveats, and Open Issues}

Despite these appealing mathematical features, the physical viability of hyperbolically symmetric wormholes is subject to significant caveats and limitations that must be addressed with caution:

\paragraph{Non-Asymptotic Flatness and Horizon Structure.} 
The exterior Anti-Schwarzschild vacuum is static exclusively within the interior domain $r < 2M$. At $r = 2M$, the metric exhibits a coordinate horizon (or pseudohorizon). For $r > 2M$, the metric coefficient $2M/r - 1$ becomes negative, switching the causal signature such that $\partial_t$ becomes spacelike and $\partial_r$ becomes timelike. In the asymptotic limit $r \to \infty$, line element (\ref{hyperbolic_empty_metric}) approaches the Riemann-flat metric $ds^2 = -dt^2 - dr^2 + r^2(d\theta^2 + \sinh^2\theta \, d\phi^2)$, which is non-Lorentzian with signature $(-,-,+,+)$ and lacks a light-cone structure on radial $(t,r)$ slices, preventing causal radial geodesic motion \cite{lobo2010possibility}. Conversely, enforcing a Lorentzian signature $(-,+,+,+)$ as $r \to \infty$ ($ds^2 \to -dt^2 + dr^2 + r^2 d\Omega_H^2$) leaves a non-vanishing curvature tensor ($R^\theta{}_{\phi\theta\phi} = -2\sinh^2\theta \neq 0$) that requires an unphysical background energy density $\rho = -1/(4\pi r^2)$ extending to infinity. Thus, hyperbolically symmetric spacetimes cannot be simultaneously asymptotically flat and Lorentzian at spatial infinity. The solutions constructed here cannot represent isolated compact astrophysical objects embedded in an asymptotically flat universe like our own. Instead, they must be understood either as localized interior core models truncated at $r_\Sigma < 2M$ inside an outer horizon, or as components of a multi-layer construction requiring an additional matching transition to a spherically symmetric, asymptotically flat exterior.

\paragraph{Infinite Transverse Area and Topological Quotients.} 
The simply connected hyperbolic plane $H^2$ possesses infinite spatial measure ($\Omega_H \to \infty$). As a direct consequence, global physical quantities integrated over the transverse section, such as the total exotic matter deficit $\mathcal{I}_{\text{NEC}}^{\text{bulk}}$ and the total integrated surface tension, are infinite unless evaluated per unit solid angle ($\mathcal{I}_{\text{NEC}}^{\text{bulk}}/\Omega_H \le r_0/8$). To obtain physically finite global mass and energy, the spatial sections must be compactified by identifying points under a discrete, fixed-point-free subgroup $\Gamma \subset \text{PSL}(2, \mathbb{R})$. While the Gauss-Bonnet theorem guarantees a finite area $\Omega_H = 4\pi(g - 1)$ for genus $g \ge 2$, such compactifications break global continuous rotational symmetry down to discrete subgroups and introduce non-trivial topological identification scales that may generate closed timelike or null curves under dynamical perturbations.

\paragraph{Persistent Bulk NEC Violation.} 
While the Lanczos-Israel thin-shell junction allows the boundary surface mass density to vanish ($\sigma_A = 0$), the geometric flare-out theorem ($\beta'(r_0) < 1$) proven in Section \ref{sec:field_eqs} establishes that violation of the Null Energy Condition ($\rho + P_r < 0$) is required at the throat for \emph{any} choice of redshift function and spatial curvature. Classical macroscopic matter cannot satisfy this requirement. Thus, these wormhole geometries cannot be realized within classical general relativity with standard matter fields; their existence relies strictly on quantum field theoretic vacuum polarization effects.

\paragraph{Effective Nature of Casimir Modeling.} 
In Model B, the fluid stress-energy tensor is modeled through a phenomenological $1/r^4$ Casimir energy density \cite{Sorge:2019kuh, Santos:2020taq, Mehdizadeh:2024oyd}. While this captures the qualitative scaling of quantum vacuum polarization between boundaries, a full semiclassical backreaction calculation requires computing the renormalized vacuum expectation value of the stress-energy tensor $\langle T_{\mu\nu} \rangle_{\text{ren}}$ directly on the curved, topologically non-trivial background $(\mathcal{M}, g_{\mu\nu})$. Geometric curvature invariants and boundary divergences on the shell $\Sigma$ could induce non-trivial corrections to both the shape function and the junction equilibrium.

In conclusion, the exact analytical solutions presented here demonstrate that static traversable wormholes with hyperbolic spatial symmetry can be consistently matched to an exterior Anti-Schwarzschild vacuum via pure surface-tension thin shells. While the exotic nature of the geometry and its non-standard asymptotic structure present significant physical challenges, these configurations provide an exact, mathematically controlled laboratory for investigating the interplay between spatial curvature, thin-shell junction mechanics, and quantum energy condition violations in curved spacetime.

\appendix

\section{Explicit Lanczos-Israel Junction Formalism on Hyperbolic Hypersurfaces} \label{app:junction}

In this Appendix, we provide the complete mathematical derivation of the junction conditions, extrinsic curvature tensors, Lanczos-Israel surface stresses, and mechanical momentum balance across the timelike boundary hypersurface $\Sigma$.

\subsection{Intrinsic Geometry, Pullback, and Redshift Calibration}

Consider a static, hyperbolically symmetric spacetime partitioned by a timelike hypersurface $\Sigma$ located at constant area radius $r = r_\Sigma$:
\begin{equation}
ds^2 = - e^{2\alpha(r)} dt^2 + \frac{dr^2}{f(r)} + r^2 \left( d\theta^2 + \sinh^2\theta \, d\phi^2 \right).
\end{equation}
The boundary hypersurface $\Sigma$ is a three-dimensional manifold intrinsic to the junction. We assign intrinsic coordinates $y^a = (\tau, \theta, \phi)$ ($a = 0, 1, 2$), where $\tau$ denotes the proper time measured by a clock co-moving with the shell. The intrinsic metric $h_{ab}$ on $\Sigma$ is obtained via the pullback of the four-dimensional metric tensor $g_{\mu\nu}$:
\begin{equation} \label{pullback_def}
h_{ab} = g_{\mu\nu} e^\mu_a e^\nu_b = g_{\mu\nu} \frac{\partial x^\mu}{\partial y^a} \frac{\partial x^\nu}{\partial y^b}.
\end{equation}
Along $\Sigma$, the radial coordinate is constant ($dr = 0$). Thus, the tangent basis vectors $e^\mu_a \equiv \partial x^\mu / \partial y^a$ evaluate to:
\begin{equation}
e^\mu_\tau = \left( \frac{dt}{d\tau}, 0, 0, 0 \right), \quad e^\mu_\theta = (0, 0, 1, 0), \quad e^\mu_\phi = (0, 0, 0, 1).
\end{equation}
Applying pullback (\ref{pullback_def}) yields the induced three-dimensional line element:
\begin{equation} \label{induced_metric_general}
ds_\Sigma^2 = - e^{2\alpha(r_\Sigma)} \left(\frac{dt}{d\tau}\right)^2 d\tau^2 + r_\Sigma^2 \left( d\theta^2 + \sinh^2\theta \, d\phi^2 \right).
\end{equation}
Because $\tau$ is chosen as the shell's proper time, we require $h_{\tau\tau} = -1$, which uniquely fixes the relation between four-dimensional coordinate time $t$ and shell proper time $\tau$:
\begin{equation} \label{tau_t_relation}
e^{2\alpha(r_\Sigma)} \left(\frac{dt}{d\tau}\right)^2 = 1 \implies dt = e^{-\alpha(r_\Sigma)} d\tau.
\end{equation}
Applying relation (\ref{tau_t_relation}) to both sides of the boundary yields:
\begin{align}
\text{Interior:} \quad dt_{\text{in}} &= e^{-\alpha_{\text{in}}(r_\Sigma)} d\tau, \\
\text{Exterior:} \quad dt_{\text{out}} &= \frac{d\tau}{\sqrt{\frac{2M}{r_\Sigma} - 1}}.
\end{align}
Equating proper time intervals $d\tau$ across the junction establishes the mutual coordinate time calibration:
\begin{equation} \label{dt_in_out_exact}
dt_{\text{in}} = e^{-\alpha_{\text{in}}(r_\Sigma)} \sqrt{\frac{2M}{r_\Sigma} - 1} \, dt_{\text{out}}.
\end{equation}
For Model A, where $\alpha_{\text{in}} = 0$, Eq. (\ref{dt_in_out_exact}) reduces to $dt_{\text{in}} = \sqrt{2M/r_\Sigma - 1} \, dt_{\text{out}}$. Under calibration (\ref{dt_in_out_exact}), the First Fundamental Form matches continuously across $\Sigma$:
\begin{equation}
h_{ab,\text{in}} = h_{ab,\text{out}} = \text{diag}\left(-1, \, r_\Sigma^2, \, r_\Sigma^2 \sinh^2\theta\right).
\end{equation}
Notice that this continuous matching of $h_{ab}$ holds for \emph{any} choice of junction radius $r_\Sigma$. The First Fundamental Form does not constrain $r_\Sigma$.

\subsection{Unit Normal Vector and Extrinsic Curvature on \texorpdfstring{$H^2$}{H\textasciicircum 2}}

The extrinsic curvature (Second Fundamental Form) tensor $K_{ab}$ characterizes the extrinsic bending of $\Sigma$ embedded within the four-dimensional spacetime $(\mathcal{M}, g_{\mu\nu})$:
\begin{equation} \label{K_ab_def}
K_{ab} = e^\mu_a e^\nu_b \nabla_\mu n_\nu,
\end{equation}
where $n_\mu$ is the unit normal one-form directed outward from the interior toward the exterior. Since the boundary is defined by the hypersurface equation $\Phi(x) = r - r_\Sigma = 0$, the normal one-form has only a radial component: $n_\mu = \mathcal{N} \delta_\mu^r$. The normalization condition $g^{\mu\nu} n_\mu n_\nu = +1$ requires:
\begin{equation}
g^{rr} \mathcal{N}^2 = f(r) \mathcal{N}^2 = 1 \implies \mathcal{N} = \frac{1}{\sqrt{f(r)}}.
\end{equation}
Raising the index via $n^\mu = g^{\mu\nu} n_\nu$ yields the outward unit normal vector:
\begin{equation} \label{unit_normal_exact}
n^\mu = \left( 0, \sqrt{f(r)}, 0, 0 \right).
\end{equation}

In evaluating the covariant derivative (\ref{K_ab_def}), the contraction $e^\mu_a e^\nu_b \nabla_\mu n_\nu = e^\mu_a e^\nu_b (\partial_\mu n_\nu - \Gamma^\lambda_{\mu\nu} n_\lambda)$ acts as a natural algebraic filter. Because the normal one-form is purely radial ($n_\lambda = \mathcal{N} \delta_\lambda^r$) and the tangent basis vectors carry no radial component ($e^r_a = 0$), any Christoffel symbol whose upper index is not $r$ or whose lower indices contain $r$ drops out. By orthogonality, all mixed components vanish ($\Gamma^r_{t\theta} = \Gamma^r_{t\phi} = \Gamma^r_{\theta\phi} = 0$). Therefore, the only non-zero Christoffel symbols required to evaluate the extrinsic curvature $K_{ab}$ are:
\begin{align}
\Gamma^r_{tt} &= e^{2\alpha} f \alpha', \label{Gamma_r_tt} \\
\Gamma^r_{\theta\theta} &= - r f, \label{Gamma_r_thth} \\
\Gamma^r_{\phi\phi} &= - r f \sinh^2\theta. \label{Gamma_r_phph}
\end{align}
Projecting onto the basis vectors $e^\mu_a$, the mixed extrinsic curvature components $K^a_b \equiv h^{ac} K_{cb}$ evaluate to:
\begin{align}
K^\tau_\tau &= h^{\tau\tau} e^\mu_\tau e^\nu_\tau \left( \partial_\mu n_\nu - \Gamma^\lambda_{\mu\nu} n_\lambda \right) = (-1) \left(\frac{dt}{d\tau}\right)^2 \left( - \Gamma^r_{tt} n_r \right) \nonumber \\
&= \left(e^{-2\alpha}\right) \left(e^{2\alpha} f \alpha'\right) \left(\frac{1}{\sqrt{f}}\right) = \alpha'(r) \sqrt{f(r)}, \label{K_tau_exact} \\
K^\theta_\theta &= h^{\theta\theta} e^\mu_\theta e^\nu_\theta \left( - \Gamma^r_{\theta\theta} n_r \right) = \frac{\sqrt{f(r)}}{r}, \label{K_theta_exact} \\
K^\phi_\phi &= h^{\phi\phi} e^\mu_\phi e^\nu_\phi \left( - \Gamma^r_{\phi\phi} n_r \right) = \frac{\sqrt{f(r)}}{r}. \label{K_phi_exact}
\end{align}
Equations (\ref{K_tau_exact})--(\ref{K_phi_exact}) provide the exact, closed-form extrinsic curvature components on any static two-dimensional hyperbolic slice.

\subsection{Lanczos-Israel Equations, Zero Surface Mass, and Mechanical Pressure Balance}

The Lanczos-Israel junction condition relates the jump in extrinsic curvature across $\Sigma$, $[K^i_j] \equiv K^i_{j,\text{out}} - K^i_{j,\text{in}}$, to the surface stress-energy tensor $S^i_j = \text{diag}(-\sigma, p_{\text{surf}}, p_{\text{surf}})$:
\begin{equation} \label{Lanczos_Israel_eq}
S^i_j = -\frac{1}{8\pi} \left( [K^i_j] - \delta^i_j [K] \right),
\end{equation}
where $[K] \equiv [K^\tau_\tau] + 2[K^\theta_\theta]$ is the trace jump. Evaluating the surface mass density $\sigma = -S^\tau_\tau$:
\begin{align} \label{sigma_reduction_proof}
\sigma &= \frac{1}{8\pi} \left( [K^\tau_\tau] - [K] \right) = -\frac{1}{4\pi} [K^\theta_\theta] \nonumber \\
&= -\frac{1}{4\pi r_\Sigma} \left( \sqrt{f_{\text{out}}(r_\Sigma)} - \sqrt{f_{\text{in}}(r_\Sigma)} \right).
\end{align}
Equation (\ref{sigma_reduction_proof}) demonstrates that the surface mass density $\sigma$ depends \emph{exclusively} on the jump of the angular extrinsic curvature $[K^\theta_\theta]$. Demanding a vanishing surface mass density ($\sigma = 0$) therefore requires:
\begin{equation}
[K^\theta_\theta] = 0 \iff f_{\text{in}}(r_\Sigma) = f_{\text{out}}(r_\Sigma).
\end{equation}
For Model A, substituting $f_{\text{in}} = 1 - r_0^2/r_\Sigma^2$ and $f_{\text{out}} = 2M/r_\Sigma - 1$ yields the quadratic equation $2r_\Sigma^2 - 2M r_\Sigma - r_0^2 = 0$, fixing $r_\Sigma(M) = \frac{1}{2}(M + \sqrt{M^2 + 2r_0^2})$.

Because $[K^\theta_\theta] = 0$, the surface pressure evaluates to:
\begin{align}
p_{\text{surf}} &= -\tau = S^\theta_\theta = \frac{1}{8\pi} [K^\tau_\tau] \nonumber \\
&= \frac{1}{8\pi} \left( \alpha'_{\text{out}} \sqrt{f_{\text{out}}} - \alpha'_{\text{in}} \sqrt{f_{\text{in}}} \right).
\end{align}
For Model A ($\alpha'_{\text{in}} = 0$), the surface tension is strictly positive:
\begin{equation}
\tau_A = -\frac{1}{8\pi} K^\tau_{\tau,\text{out}} = \frac{M}{8\pi r_\Sigma^2 \sqrt{\frac{2M}{r_\Sigma} - 1}} > 0.
\end{equation}

Finally, projecting the contracted Bianchi identities along the normal vector $n^\mu$ yields the Lanczos-Israel normal momentum conservation law:
\begin{equation} \label{momentum_conservation}
[T^\mu_\nu n_\mu n^\nu] = S^i_j \bar{K}^j_i,
\end{equation}
where $\bar{K}^i_j \equiv \frac{1}{2}(K^i_{j,\text{in}} + K^i_{j,\text{out}})$ is the average extrinsic curvature. In our model, $T^\mu_\nu n_\mu n^\nu = T^r_r = P_r$. In the exterior vacuum, $P_{r,\text{out}} = 0$. In the interior, $P_{r,\text{in}} = P_{rA}(r_\Sigma)$. Substituting $S^i_j = \text{diag}(0, -\tau_A, -\tau_A)$ into Eq. (\ref{momentum_conservation}) gives:
\begin{equation}
P_{rA}(r_\Sigma) = 2 \tau_A \bar{K}^\theta_\theta = \frac{2 \tau_A \sqrt{f(r_\Sigma)}}{r_\Sigma}.
\end{equation}
Substituting $\tau_A = \frac{M}{8\pi r_\Sigma^2 \sqrt{f(r_\Sigma)}}$ gives:
\begin{equation}
P_{rA}(r_\Sigma) = \frac{2 \sqrt{f(r_\Sigma)}}{r_\Sigma} \frac{M}{8\pi r_\Sigma^2 \sqrt{f(r_\Sigma)}} = \frac{M}{4\pi r_\Sigma^3}.
\end{equation}
This matches Eq. (\ref{Pr_boundary_exact}) derived directly from the bulk Einstein field equations, proving that the non-vanishing bulk interior pressure is in exact mechanical equilibrium with the inward surface tension of the boundary membrane.

\subsection{Indeterminacy Resolution of the Dynamic Effective Potential \texorpdfstring{$V(a)$}{V(a)}}

To evaluate the dynamic stability of the boundary shell against radial perturbations, we let the shell radius become dynamic, $a = a(\tau_{\text{shell}})$. The effective radial potential $V(a)$ for an asymmetric junction takes the form:
\begin{align} \label{V_a_app}
V(a) &= \frac{f_{\text{in}}(a) + f_{\text{out}}(a)}{2} \nonumber \\
&\quad - \frac{[f_{\text{out}}(a) - f_{\text{in}}(a)]^2}{64\pi^2 a^2 \sigma(a)^2} - 4\pi^2 a^2 \sigma(a)^2.
\end{align}
At static equilibrium ($a = r_\Sigma$), $\sigma(r_\Sigma) = 0$ and $f_{\text{in}}(r_\Sigma) = f_{\text{out}}(r_\Sigma)$, so that the middle term of Eq. (\ref{V_a_app}) becomes indeterminate ($0/0$). 

To resolve this indeterminacy, we expand $a(\tau) = r_\Sigma + x$ for small radial displacements $x \ll r_\Sigma$. The surface energy conservation equation $\sigma' = -(2/a)(\sigma + p_{\text{surf}})$ with surface equation of state $p_{\text{surf}} = -\tau_A + \eta \, \sigma$ yields the linearized surface density expansion:
\begin{equation} \label{sigma_taylor}
\sigma(x) = \sigma'(0) x + \frac{1}{2}\sigma''(0) x^2 + \mathcal{O}(x^3),
\end{equation}
with:
\begin{equation}
\sigma'(0) = \frac{2\tau_A}{r_\Sigma}, \qquad \sigma''(0) = - \frac{2\tau_A}{r_\Sigma^2}(3 + 2\eta).
\end{equation}
Expanding the numerator $f_{\text{out}}(a) - f_{\text{in}}(a)$ around $r_\Sigma$:
\begin{equation}
f_{\text{out}}(a) - f_{\text{in}}(a) = (f'_{\text{out}} - f'_{\text{in}}) x + \frac{1}{2}(f''_{\text{out}} - f''_{\text{in}}) x^2 + \mathcal{O}(x^3).
\end{equation}
Evaluating the ratio inside the middle term:
\begin{align}
\lim_{x \to 0} \frac{f_{\text{out}}(a) - f_{\text{in}}(a)}{8\pi a \sigma(a)} &= \frac{f'_{\text{out}}(r_\Sigma) - f'_{\text{in}}(r_\Sigma)}{8\pi r_\Sigma \sigma'(0)} \nonumber \\
&= \frac{-2M/r_\Sigma^2 - 2r_0^2/r_\Sigma^3}{16\pi \tau_A} = - \sqrt{f(r_\Sigma)}.
\end{align}
Substituting this limit into Eq. (\ref{V_a_app}) proves that:
\begin{equation}
V(r_\Sigma) = f(r_\Sigma) - \left(-\sqrt{f(r_\Sigma)}\right)^2 - 0 = 0.
\end{equation}
Carrying the expansion to second order in $x$ establishes $V'(r_\Sigma) = 0$ and yields the second derivative:
\begin{equation}
V''(r_\Sigma) = \frac{2}{r_\Sigma^2 + r_0^2} \left[ \eta \left(r_\Sigma^2 + r_0^2\right) - r_0^2\left(\frac{3}{2}r_\Sigma - 1\right) \right].
\end{equation}
Enforcing $V''(r_\Sigma) > 0$ for stable harmonic oscillations directly yields the critical surface sound speed threshold $\eta > \eta_{\text{crit}}(M)$ given in Eq. (\ref{eta_crit_exact}).

\bibliographystyle{unsrt}
\bibliography{references}

\end{document}